\documentclass[sigplan,nonacm]{acmart}
\renewcommand\footnotetextcopyrightpermission[1]{}
\usepackage{amsmath}
\usepackage{graphicx}
\usepackage{textcomp}
\usepackage{xcolor}
\usepackage{tcolorbox}
\tcbset{
takeaway/.style={
    colback=gray!5,
    colframe=black!70,
    boxrule=0.5pt,
    arc=2mm,
    left=2mm,right=2mm,top=1mm,bottom=1mm,
    fonttitle=\bfseries,
}
}
\usepackage[dvipsnames]{xcolor}
\usepackage{subcaption}
\usepackage{multirow}
\usepackage[linesnumbered,ruled,vlined]{algorithm2e}
\usepackage{diagbox}
\usepackage{boldline}
\usepackage{booktabs}
\usepackage{colortbl}
\usepackage{bbding}
\usepackage{array}
\usepackage{makecell}
\usepackage{tabularx}
\usepackage{hyperref}
\usepackage{xspace}
\definecolor{MintGreen}{HTML}{32CD32}
\definecolor{SalmonRed}{HTML}{F08080}
\definecolor{LightGray}{HTML}{DCDCDC}
\definecolor{SlateGray}{RGB}{90,100,110}
\definecolor{LowRed}{RGB}{210,80,80}
\definecolor{MediumYellow}{RGB}{204,153,0}
\definecolor{HighGreen}{RGB}{80,160,100}
\def\BibTeX{{\rm B\kern-.05em{\sc i\kern-.025em b}\kern-.08em
    T\kern-.1667em\lower.7ex\hbox{E}\kern-.125emX}}
\AtBeginDocument{%
  \providecommand\BibTeX{{%
    Bib\TeX}}}

\begin{document}

\newcommand{\method}{{REFORGE}\xspace}
\title[]{REFORGE: \underline{Re}thinking KV Management \underline{for} Efficient \underline{Ge}nerative Recommendation Serving}

\author{Ruiyang Chen}
\email{chenruiyang@sjtu.edu.cn}
\affiliation{%
  \institution{Shanghai Jiao Tong University}
  \city{Shanghai}
  \country{China}
}

\author{Pingyi Huo}
\email{huopingyi1@huawei.com}
\affiliation{%
  \institution{Huawei Technologies Co., Ltd.}
  \city{Shanghai}
  \country{China}
}

\author{Zhuoran Song}
\authornote{Zhuoran Song is the corresponding author.}
\email{songzhuoran@sjtu.edu.cn}
\correspondingauthor
\affiliation{%
  \institution{Shanghai Jiao Tong University}
  \city{Shanghai}
  \country{China}
}

\author{Yihan Lu}
\email{luyihan021@sjtu.edu.cn}
\affiliation{%
  \institution{Shanghai Jiao Tong University}
  \city{Shanghai}
  \country{China}
}

\author{Xiaolong Lin}
\email{linloong@sjtu.edu.cn}
\affiliation{%
  \institution{Shanghai Jiao Tong University}
  \city{Shanghai}
  \country{China}
}

\author{Haozhe Jiang}
\email{jianghaozhe@sjtu.edu.cn}
\affiliation{%
  \institution{Shanghai Jiao Tong University}
  \city{Shanghai}
  \country{China}
}

\author{Baolong Cui}
\email{cuibaolong1@huawei.com}
\affiliation{%
  \institution{Huawei Technologies Co., Ltd.}
  \city{Shanghai}
  \country{China}
}

\author{Tingkai Wang}
\email{wangtingkai@huawei.com}
\affiliation{%
  \institution{Huawei Technologies Co., Ltd.}
  \city{Shanghai}
  \country{China}
}

\author{Xiaoyao Liang}
\email{liang-xy@cs.sjtu.edu.cn}
\affiliation{%
  \institution{Shanghai Jiao Tong University}
  \city{Shanghai}
  \country{China}
}

\author{Yunfei Du}
\email{duyunfei5@huawei.com}
\affiliation{%
  \institution{Huawei Technologies Co., Ltd.}
  \city{Shanghai}
  \country{China}
}

\author{Haibing Guan}
\email{hbguan@sjtu.edu.cn}
\affiliation{%
  \institution{Shanghai Jiao Tong University}
  \city{Shanghai}
  \country{China}
}


\begin{abstract}
Generative recommendation (GR) has emerged as a promising paradigm for ranking over long user interaction histories, but efficient serving still remains challenging. Existing systems mainly follow two paradigms: full recomputation incurs excessive online NPU computation, while full KV caching reduces computation at the cost of a prohibitive cache footprint and expensive remote KV accesses. Moreover, KV cache optimizations from LLM serving rely on shared or similar content across requests and do not capture the heterogeneous structure of the GR history KV cache.

To enable efficient long-history GR serving, we present \method, a system that jointly optimizes KV management and NPU configuration. Our key insight is to manage action-KV and item-KV differently: the small action space enables intra-user reuse, while the large item space calls for hybrid caching and recomputation. Based on this insight, \method makes three contributions. First, it reuses highly similar action-KV within local history windows, reducing redundant storage and memory accesses while preserving recommendation quality. Second, it combines user-activity-aware KV placement with cost-guided selective item-KV recomputation, balancing remote KV access and NPU computation. Third, it introduces an area-normalized Cube/Vector cycle metric and searches area- and power-constrained NPU configurations that better match GR execution. Evaluations on real-world recommendation datasets show that \method improves serving throughput by an average of $3.035\times$ over full KV caching with negligible accuracy loss.

\end{abstract}

\settopmatter{printacmref=false}

\maketitle

\section{Introduction}

Recommendation systems are central to large-scale online services, serving billions of users each day and generating substantial business value~\cite{recommend1,recommend2,recommend3Youtube}.
Generative recommendation (GR) applies the attention mechanism used in large language models (LLMs)~\cite{vaswani2023attentionneed} to the recommendation systems, enabling GR to learn user preferences from long interaction histories~\cite{GRBAT,GRHSTU,GRMTGR,GRLonger,GROneRec,GRMTServe,GROneTrans}. Each request is represented as a sequence of history tokens and candidate tokens, which the model processes to score and rank the candidates.
The history tokens interleave item and action tokens that represent a user's past interactions and typically span 4K--8K tokens, whereas the candidate tokens contain only a few hundred items to be ranked. Representative GR models such as HSTU~\cite{GRHSTU} have significantly improved online recommendation performance and have been deployed in large-scale recommendation systems at Meta and Meituan~\cite{GRHSTU,GRMTGR}. These deployments make efficient GR serving an important and practical system problem.

To understand the performance bottlenecks in GR serving, we examine two common paradigms: \emph{full recomputation} and \emph{full KV caching}. Full recomputation, adopted by HSTU and OneRec~\cite{GRHSTU,GROneRec}, retrieves the embeddings of the history and candidate tokens and executes the complete GR model online, similar to LLM prefill. However, the long user histories introduce substantial computation overhead, making full recomputation unable to meet the strict latency requirements of GR serving~\cite{GRBAT,GRMTServe}. To avoid redundant computation, systems such as OneTrans and MTServe~\cite{GRBAT,GRMTServe,GRLonger,GROneTrans} precompute user history KV offline and reuse them during inference. Nevertheless, the large-scale deployment of full KV caching introduces a storage bottleneck: with $10^5$ users and 8K-token histories, the KV footprint reaches 38.4~TB, requiring history KV to be stored in a remote SSD. The resulting data movement overhead prevents full KV caching from achieving low-latency GR serving. 


\begin{figure*}[t]       
    \centering
    \includegraphics[width=0.88\textwidth]{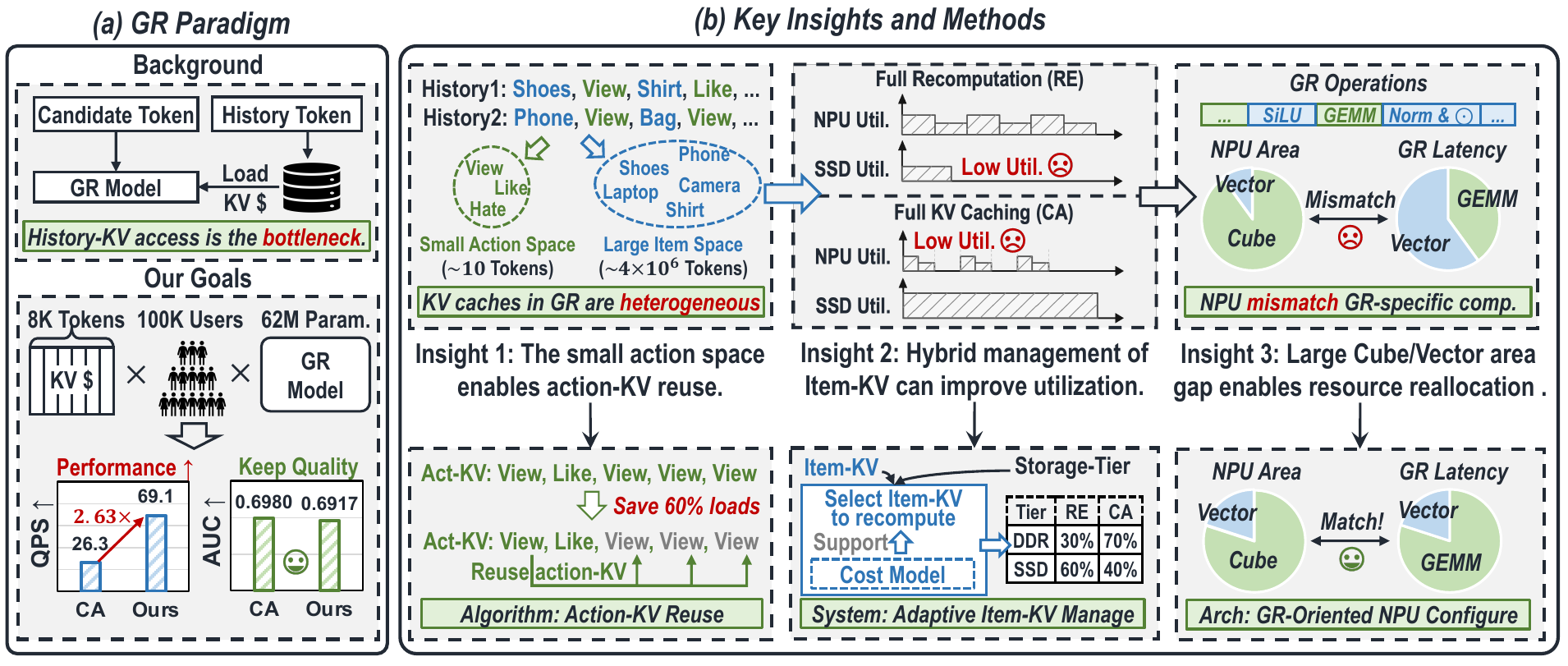}
    \caption{Overview of REFORGE.}
    \label{fig:intro_overview}
\end{figure*}

Given the importance of KV management, a natural question is whether KV cache optimizations from LLM serving can be applied to GR. In LLM serving, techniques such as prefix caching~\cite{prefixcachechunkattention,prefixcacheKVflow,prefixcachePromptCache} and KV approximation~\cite{CacheBlend,CacheSliede} reduce KV overhead by exploiting shared prefixes or similar KV states across requests. \emph{However, GR histories are highly personalized in their items, actions, and ordering, leaving little opportunity for inter-user reuse.} This mismatch motivates us to rethink KV cache management for GR. \textbf{Our key insight is that the GR history KV cache is heterogeneous, unlike the homogeneous prompt KV cache in LLM serving.} Specifically, GR history KV consists of action-KV and item-KV generated from token spaces with different characteristics, creating distinct optimization opportunities. 
Building upon this, we develop \method, an efficient GR serving system that jointly optimizes action-KV and item-KV management with a GR-oriented NPU configuration, as shown in Fig.~\ref{fig:intro_overview}.


\noindent\textbf{Action-KV management.}
Our first observation is that the small action space creates abundant reuse opportunities within each user history. Although complete histories rarely overlap across users, the same action types occur repeatedly within each history. Based on this insight, \method reuses action-KV within each history instead of seeking inter-user reuse, as illustrated by the reuse of action-KV for \texttt{View} in the left of Fig.~\ref{fig:intro_overview}(b). Since nearby occurrences of the same action produce more similar action-KV and this similarity decreases with distance, \method limits reuse to a local window, reducing action-KV storage and access overhead while preserving recommendation quality.


\noindent\textbf{Item-KV management.}
Unlike action-KV, item-KV provides limited reuse opportunities due to the much larger item space. Our second observation is that KV caching and recomputation use complementary resources: caching avoids redundant computation at the cost of memory capacity and bandwidth, whereas recomputation reduces KV movement by trading additional NPU computation. Therefore, a hybrid caching and recomputation strategy is needed to balance computation and memory resources, as shown in the middle of Fig.~\ref{fig:intro_overview}(b). The optimal balance depends on the storage location and access cost of KV, as recomputation becomes more beneficial when KV access incurs higher latency (e.g., a recomputation ratio of 30\% for \texttt{DDR} versus 60\% for \texttt{SSD}). \method thus develops an adaptive item-KV management scheme that employs a performance cost model to determine the latency-optimal hybrid policy under different deployment conditions.

\noindent\textbf{GR-oriented NPU configuration.}
After reducing KV overhead, \method reveals another challenge: existing NPUs are primarily designed for LLM inference, where GEMM dominates execution and motivates a large allocation of compute resources to Cube units~\cite{TPU,MetaMTIA,Ascend}. In contrast, GR models remove GEMM-heavy components such as FFNs and exhibit a higher proportion of Vector operations, leading to an imbalance between Cube and Vector resources. Since Vector units occupy much less area than Cube units, reallocating a small amount of Cube area can significantly improve GR execution efficiency. The resulting resource balance is illustrated in the right of Fig.~\ref{fig:intro_overview}(b). \method therefore leverages the performance cost model to explore well-balanced Cube/Vector configurations under the area and power budgets.

We evaluate \method across multiple real-world recommendation datasets and workload settings. Compared with full KV caching, \method improves serving throughput by an average of $3.035\times$ with negligible accuracy loss.

\section{Background and Related Works}
\label{sec:background}

\subsection{Preliminaries}

\subsubsection{Recommendation Pipeline}
\label{sec:recommendation_pipeline}

Recommendation is a core workload in large-scale Internet services and directly affects business metrics such as click-through rate (CTR) and revenue~\cite{recommend1,recommend2,recommend3Youtube}. An industrial recommendation system must select a small set of relevant items from a catalog containing millions or billions of items under strict latency constraints. To handle this scale, recommendation systems commonly use a multi-stage pipeline, which can be simplified into two main stages: retrieval and ranking~\cite{recommend3Youtube, recommend4, recommend5}.

\textbf{Retrieval} first narrows the full item catalog to a few hundred candidates. Since this stage searches the largest candidate set, it prioritizes recall and throughput and typically uses lightweight methods such as hashing~\cite{HASHANNS}, approximate nearest-neighbor search~\cite{PQANNS}, or rule-based filtering~\cite{collaborativeFilter}. \textbf{Ranking} then assigns a more precise score to each retrieved candidate using the candidate features, user information, and interaction history. Since only a few hundred candidates remain, ranking can use more expressive models, including Deep Learning Recommendation Models (DLRMs)~\cite{DLRM1,recommend3Youtube,DLRM3,DLRM4,DLRM5,DLRM6} and Generative Recommendation (GR)~\cite{GRBAT,GRHSTU,GRLonger,GRMTGR,GRMTServe,GROneRec,GROneTrans} models, to capture fine-grained user preferences. Ranking determines the final item order shown to the user and is therefore a particularly important stage in production recommendation systems. \emph{This work focuses on accelerating GR inference in the ranking stage.}

\subsubsection{Generative Recommendation (GR)}
\label{sec:gr_background}

GR formulates recommendation as sequence modeling over user interactions. Hierarchical Sequential Transduction Unit (HSTU)-based GR models~\cite{GRHSTU} have delivered substantial gains in recommendation quality over DLRMs and have been deployed at scale by Meta and Meituan~\cite{GRHSTU,GRMTGR}. We therefore use HSTU as the representative GR model and describe its inference flow.

\noindent\textbf{GR Input.}
A GR request contains two types of tokens: \emph{history tokens} and \emph{candidate tokens}. Unlike the prompts processed by LLMs, history tokens in GR consist of interleaved item and action tokens, $\mathcal{H}=[i_0,a_0,i_1,a_1,\ldots,i_{N-1},a_{N-1}]$, where $a_n$ denotes the user's action on item $i_n$. Item tokens correspond to a large number of distinct items, whereas action tokens represent only a few interaction types, such as click, view, or like (see Table~\ref{tab:dataset_statistics}). Candidate tokens $\mathcal{C}=[c_0,c_1,\ldots,c_{M-1}]$ represent items returned by the retrieval stage. To capture long-term user preferences, GR models typically process 4K--8K history tokens but only several hundred candidate tokens per request. These heterogeneous history tokens therefore dominate the input sequence length.

\noindent\textbf{GR Inference.}
GR retrieves the embeddings of the history tokens $\mathcal{H}$ and candidate tokens $\mathcal{C}$ and applies a preprocessing function to obtain the input hidden states:

\begin{equation}
X
=
\operatorname{Preprocess}
\left(
E[\mathcal{H}\Vert\mathcal{C}]
\right),
\label{eq:gr_input_embedding}
\end{equation}

where $E[\cdot]$ denotes embedding lookup and $\Vert$ denotes sequence concatenation. The hidden states are then processed by multiple layers, each consisting of pointwise projection, spatial aggregation, and pointwise transformation:

\begin{gather}
U(X),V(X),Q(X),K(X)
=
\operatorname{Split}
\left(
\phi_1\left(f_1(X)\right)
\right),
\label{eq:hstu_projection}
\\
A(X)V(X)
=
\phi_2
\left(
Q(X)K(X)^{\mathsf{T}}
+
\mathrm{RAB}^{p,t}
\right)
V(X),
\label{eq:hstu_attention}
\\
Y(X)
=
f_2
\left(
\operatorname{Norm}\left(A(X)V(X)\right)
\odot U(X)
\right).
\label{eq:hstu_gating}
\end{gather}


Here, $f_1$ and $f_2$ are linear projections, $\phi_1$ and $\phi_2$ denote SiLU activation functions, $\mathrm{RAB}^{p,t}$ incorporates positional and temporal information, and $\odot$ denotes element-wise multiplication. Since GR ranking is latency-sensitive, GR model removes the expensive feed-forward network (FFN) commonly used in LLMs and instead applies a lightweight pointwise transformation after spatial aggregation~\cite{GRHSTU}. In the remainder of this paper, we refer to the per-layer K and V states generated for history item and action tokens as \textbf{item-KV} and \textbf{action-KV}, respectively.

\subsubsection{NPU Cores}
\label{sec:gr_npu_background}

NPUs such as Meta MTIA~\cite{MetaMTIA} and Huawei Ascend~\cite{Ascend} are used in industrial to improve recommendation serving efficiency. Taking Ascend NPU~\cite{Ascend} as an example, it combines GEMM-oriented \emph{Cube cores} with general-purpose SIMD \emph{Vector cores}.
Each Cube core contains 4096 multiply-accumulate (MAC) units for $16\times16\times16$ matrix computations, providing approximately 8~TFLOPS at 1~GHz. In contrast, a Vector core uses parallel compute lanes to execute complex operations such as normalization and SiLU. Its \emph{Vector width} specifies the number of bits processed in parallel. For example, a 2048-bit Vector core processes $2048/16=128$ BF16 elements in parallel, providing a peak throughput of 256~GFLOPS at 1~GHz. Existing NPUs are designed for applications like LLM, whose computation is dominated by GEMM-based operations. Instead, GR relies much more heavily on Vector operations such as pointwise transformation, making the compute-resource allocation of existing NPUs away from the sweet point for GR and motivating the resource reconfiguration introduced in Section~\ref{sec:npu_configuration}.



\subsection{Related Works}
\label{sec:related_works}

\subsubsection{GR Serving Systems.}
\label{sec:gr_serving_systems}

We discuss GR serving through two execution paradigms: \emph{full recomputation} and \emph{full KV caching}, which differ in whether history KV is recomputed for each request or stored for reuse.

\noindent\textbf{Full recomputation.}
Several works have explored full recomputation for GR serving, including Meta's HSTU~\cite{GRHSTU} and Kuaishou's OneRec~\cite{GROneRec}. To avoid the storage cost of per-user KV cache, this paradigm retrieves the history embeddings and processes the complete history through all model layers. For GR ranking, this recomputes the item-KV and action-KV needed to score the candidates. Since history tokens dominate the input sequence, full recomputation incurs substantial online computation that grows with the history length.

\noindent\textbf{Full KV caching.}
Representative works on the full KV caching paradigm include Alibaba's BAT~\cite{GRBAT}, ByteDance's OneTrans~\cite{GROneTrans}, and Meituan's MTServe~\cite{GRMTServe}. To avoid recomputing the history for every request, this paradigm exploits the fact that user histories are known before online ranking, allowing their KV to be precomputed and stored. With an up-to-date history cache, GR ranking computes only the candidate tokens and reads the cached item-KV and action-KV for attention. This reduces online computation but requires storing a separate history KV cache for each user. 

\begin{tcolorbox}[takeaway, title=Takeaway 1]
\textit{Full recomputation incurs high compute costs, while full KV caching incurs high storage and access costs. This calls for a hardware-aware execution paradigm that takes advantage of both approaches.}
\end{tcolorbox}

\subsubsection{KV Cache Optimizations}
\label{sec:kv_cache_optimizations}

Most existing KV cache optimizations are designed for LLM serving. We discuss two representative directions, \emph{prefix KV cache reuse} and \emph{KV cache approximation}, and examine their limitations when extended to GR. Prefix KV cache reuse stores the KV of a common prompt prefix and shares them across requests. Prompt Cache~\cite{prefixcachePromptCache} applies this approach to LLM requests that share system prompts, templates, or other prefix content. 
BAT~\cite{GRBAT} extends prefix KV cache reuse to GR by reordering history and candidate tokens. Since personalized histories rarely share prefixes across users, BAT places candidates first, allowing requests with the same candidates to reuse candidate-KV. However, candidate tokens account for only a small fraction of the input ($\approx3.0\%$ with 128 candidate tokens and 4K history tokens), while history tokens dominate the KV footprint. Prefix reuse therefore provides limited benefit ($<5\%$), leaving the history's item-KV and action-KV overhead unchanged.

Compared with prefix KV cache reuse, KV cache approximation offers a broader opportunity because it is not restricted to identical request prefixes. CacheBlend~\cite{CacheBlend} precomputes the KV of individual context chunks and uses them to approximate the KV required when these chunks appear in new LLM requests. This design is effective for LLM applications like retrieval-augmented generation (RAG), where different requests often retrieve the same documents or context chunks. However, GR histories do not exhibit such cross-request overlap: each user has a highly personalized sequence with different item tokens and action tokens. Consequently, the existing LLM-oriented KV cache approximation cannot be directly applied to GR.

\begin{tcolorbox}[takeaway, title=Takeaway 2]
\textit{Unlike LLM KV cache, GR KV cache is semantically heterogeneous: item-KV and action-KV exhibit fundamentally different characteristics and redundancy, requiring a new KV cache management strategy tailored for GR.
}
\end{tcolorbox}
\section{Challenges and Motivations}
\label{sec:challenges_motivations}

We identify three challenges in GR inference at the algorithm, system, and architecture levels, along with observations that motivate the corresponding components of \method.

\noindent\textbf{Challenge 1: LLM-oriented KV cache optimizations provide limited inter-user reuse in GR.}
LLM-oriented KV reuse exploits shared input content across requests, but personalized GR histories differ in their items, actions, and ordering. The resulting action-KV and item-KV are user-specific, requiring a separate history KV cache for each user. For a 12-layer GR model with an 8K-token history, this cache occupies approximately 384~MB per user, totaling 38.4~TB for $10^5$ users. This footprint exceeds HBM and DRAM capacity, forcing most history KV to reside in SSD and increasing online access latency.

\begin{table}[t]
\centering
\caption{CKSim~\cite{CacheBlend} of action-KVs at different token distances.
Each entry reports KuaiRand-1K / MovieLens-20M.}
\label{tab:kv_similarity}
\renewcommand{\arraystretch}{0.95}
\resizebox{\columnwidth}{!}{%
\begin{tabular}{ccccc}
\toprule
\multirow{2}{*}{Distance}
& \multicolumn{2}{c}{K CKSim~$\uparrow$}
& \multicolumn{2}{c}{V CKSim~$\uparrow$} \\
\cmidrule(lr){2-3}\cmidrule(lr){4-5}
& Same act. & Different act.
& Same act. & Different act. \\
\midrule
64  & 0.9997/0.9908 & 0.3974/0.5790 & 0.9998/0.9928 & 0.3661/0.5884 \\
128 & 0.9998/0.9551 & 0.3831/0.4574 & 0.9999/0.9607 & 0.3404/0.4503 \\
256 & 0.9990/0.9146 & 0.3806/0.3902 & 0.9991/0.9056 & 0.3342/0.3744 \\
512 & 0.9995/0.8180 & 0.3708/0.4325 & 0.9996/0.7990 & 0.3311/0.4234 \\
\bottomrule
\end{tabular}%
}
\end{table}

\noindent\textbf{Observation 1: The small action space in GR enables intra-user action-KV reuse.}
\label{obs:action_kv_reuse}
Although complete histories differ across users, action tokens are drawn from a small set of types. KuaiRand-1K, for example, contains only 8 action types compared with 4,369,953 items (Table~\ref{tab:dataset_statistics}), creating many occurrences of the same action within a history. Crucially, our measurements in Table~\ref{tab:kv_similarity} show that same-action pairs consistently exhibit much higher cosine similarity (CKSim)~\cite{CacheSliede} than different-action pairs on both KuaiRand-1K~\cite{kuairand} and MovieLens-20M~\cite{movielens}. This intra-user similarity motivates action-KV reuse (AKR) in Section~\ref{sec:action_reuse}, which reduces redundant action-KV storage and memory accesses.

\begin{figure}[t]       
    \centering
    \includegraphics[width=0.48\textwidth]{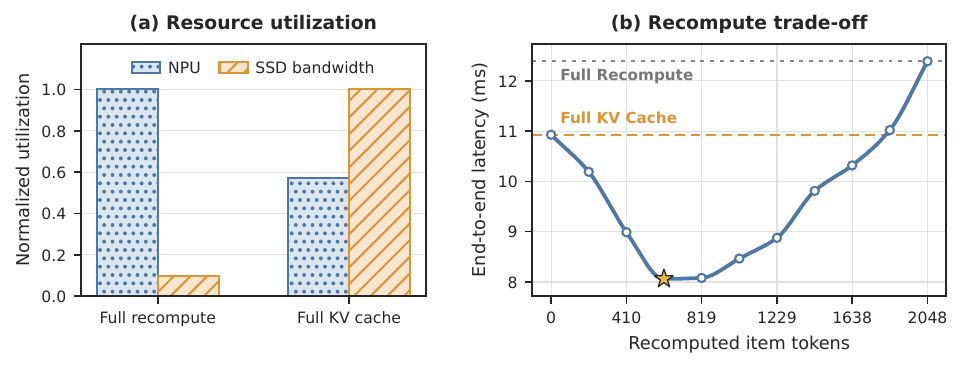}
    \caption{(a) Normalized resource utilization under full recomputation and full KV caching. (b) Serving latency vs. the number of recomputed item-KV tokens. Results are shown for HSTU-middle with 4K history tokens.}
    \label{fig:recompute}   
\end{figure}

\noindent\textbf{Challenge 2: Neither full KV caching nor full recomputation is optimal for GR.}
After AKR, item-KV dominates the remaining storage and access overhead. Full KV caching avoids recomputation but allocates fast memory without considering user activity, wasting capacity on infrequently accessed KV. Transfers from slower tiers then dominate inference, leaving normalized NPU utilization at only 57.4\% (Fig.~\ref{fig:recompute}(a)). In contrast, full recomputation eliminates persistent item-KV storage and transfers but incurs substantial online computation, with normalized memory-bandwidth utilization of only 10.0\%. Both extremes therefore leave a major hardware resource underutilized.

\begin{figure}[t]       
    \centering
    \includegraphics[width=0.48\textwidth]{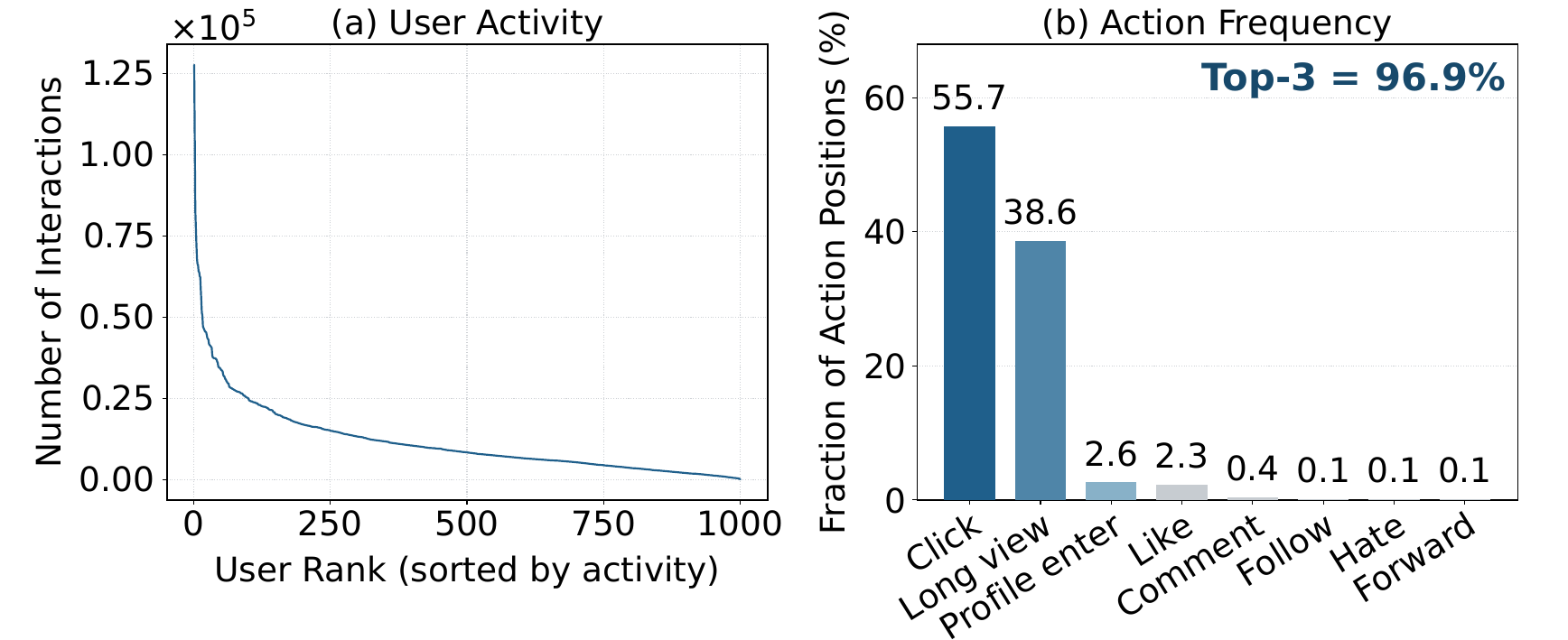}
    \caption{Distributions of (a) user activity and (b) action frequency in KuaiRand-1K~\cite{kuairand}. Both of them are highly skewed.}
    \label{fig:kuairand-1k}
\end{figure}

\noindent\textbf{Observation 2: Hybrid item-KV management takes advantage of both caching and recomputation.}
\label{obs:adaptive_kv_recomputation}
Caching and recomputation use complementary resources, allowing a hybrid policy to fetch part of the item-KV and recompute the rest. As shown in Fig.~\ref{fig:recompute}(b), latency decreases from 10.93~ms without recomputation to a minimum of 8.06~ms at 614 recomputed tokens, as transfer savings initially outweigh the added computation. Further recomputation shifts the bottleneck to NPU computation, increasing latency to 12.39~ms under full recomputation. Section~\ref{sec:adaptive_kv_scheduling} therefore models transfer and recomputation costs to select the latency-optimal hybrid policy for each request, while using the skewed user activity in Fig.~\ref{fig:kuairand-1k}(a) to guide KV placement.

\begin{table}[t!]
\centering
\caption{GR execution cycles and compute area of NPUs. Cycles are measured for HSTU-small with 4K history tokens. $R$ values closer to 1 are better.}
\label{tab:npu_cube_vector}
\resizebox{\columnwidth}{!}{%
\begin{tabular}{cccccccc}
\toprule
\multirow{2}{*}{NPU}
& \multicolumn{3}{c}{Execution Cycles}
& \multicolumn{3}{c}{Compute Area (mm$^2$)}
& \multirow{2}{*}{$R$} \\
\cmidrule(lr){2-4}
\cmidrule(lr){5-7}
& Cube & Vector & C/V
& Cube & Vector & C/V
& \\
\midrule
Ascend NPU1
& 6.82e4
& 2.38e5
& 0.29$\times$
& 82.24
& 22.40
& 3.67$\times$
& 0.08$\times$ \\
Ascend NPU2
& 9.09e4
& 1.57e5
& 0.58$\times$
& 61.68
& 33.60
& 1.84$\times$
& 0.31$\times$ \\
Ascend NPU3
& 4.55e4
& 7.87e4
& 0.58$\times$
& 123.36
& 67.20
& 1.84$\times$
& 0.31$\times$ \\
MTIA 2i
& 1.36e5
& 4.75e5
& 0.29$\times$
& 41.12
& 11.20
& 3.67$\times$
& 0.08$\times$ \\
\bottomrule
\end{tabular}%
}
\end{table}

\noindent\textbf{Challenge 3: Existing NPUs are poorly matched to GR-specific computation.}
Commercial NPUs allocate most compute area to Cube units for GEMM-dominated workloads. We quantify whether this allocation matches GR using the area-normalized cycle ratio $R=\frac{\texttt{Cube Cycle}/\texttt{Cube Area}}{\texttt{Vector Cycle}/\texttt{Vector Area}}$, where values closer to 1 indicate a better match between resources and execution demand. However, GR exhibits $R$ values of only $0.08\times$--$0.31\times$ on representative NPUs (Table~\ref{tab:npu_cube_vector}). This reveals that Vector units bear substantially higher execution demand per unit area, making them a bottleneck during GR inference.



\begin{figure}[t]       
    \centering
    \includegraphics[width=0.32\textwidth]{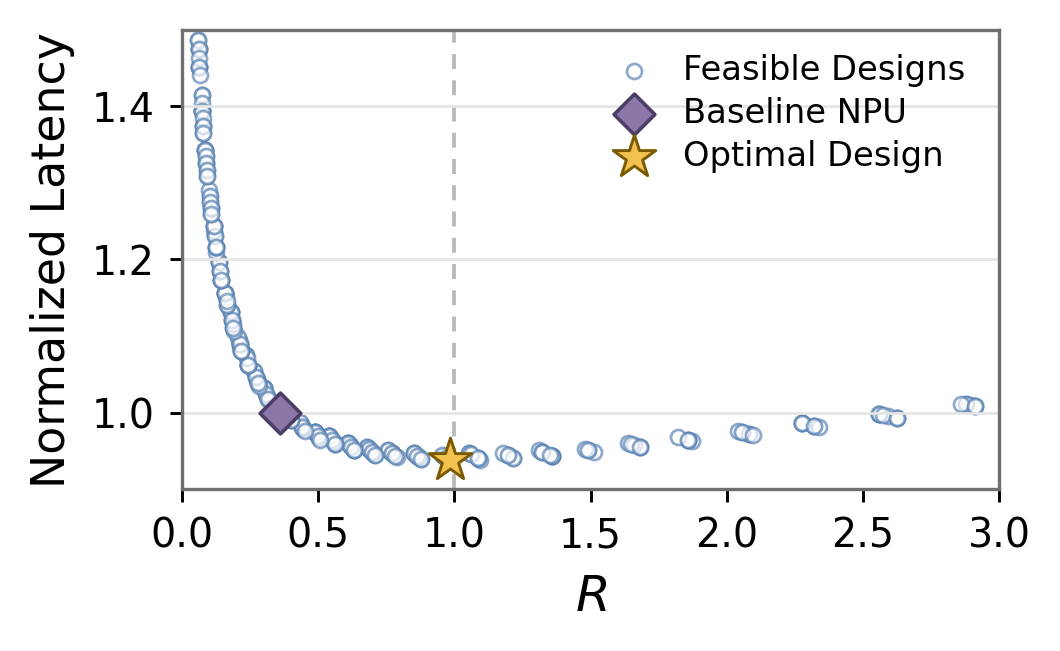}
    \caption{Serving latency across feasible Cube/Vector configurations for Ascend NPU3 under its original area budgets.}
    \label{fig:NPU_R_DSE}
\end{figure}

\noindent\textbf{Observation 3: The large Cube/Vector area difference enables effective resource reallocation for GR.}
\label{obs:cube_vector_reallocation}
Because Vector units occupy much less area than Cube units, reallocating a small amount of Cube area can substantially increase Vector throughput. As shown in Fig.~\ref{fig:NPU_R_DSE}, this reallocation initially reduces latency under a fixed compute-area budget, but further reductions in Cube throughput eventually outweigh the Vector-side benefit. This trade-off creates a GR-specific $R$ sweet point. Section~\ref{sec:npu_configuration} therefore explores Cube/Vector configurations under area and power constraints to identify the latency-optimal design.

\section{Action-KV Reuse Algorithm}
\label{sec:action_reuse}

In this section, we propose the \emph{action-KV reuse (AKR) algorithm} to exploit the high similarity among action-KV. The key insight is that, instead of storing all similar action-KV, AR retains only representative action-KV as anchors and encodes the remaining ones using lightweight reuse metadata. During inference, the omitted action-KV are reconstructed on demand by reusing the corresponding anchor according to the metadata. In this way, AKR substantially reduces action-KV storage and access overhead.



\subsection{AKR Design}
\label{sec:ar_design}

Given that action-KV corresponding to the same action are highly similar, AKR identifies and eliminates redundant action-KV in three steps. First, it restricts reuse to a local window, ensuring that only sufficiently similar action-KV are grouped together. Second, within each window, AKR prioritizes frequently occurring actions to maximize reuse opportunities. For each selected action, AKR retains one action-KV as an anchor and replaces the remaining similar action-KV with metadata. Finally, during online inference, the metadata maps the retained anchor to the corresponding positions, reconstructing the complete action-KV sequence.

\noindent\textbf{Local Window Constraint.}
The local-window constraint limits how far an anchor can be reused. For the same action, action-KV similarity decreases as the sequence distance increases. Table.~\ref{tab:kv_similarity} proves this trend on both KuaiRand-1K and MovieLens-20M. For example, on MovieLens-20M, the CKSim~\cite{CacheSliede} of action-K/action-V decreases from 0.9908/0.9928 for distances of 64 to 0.8180/0.7990 for distances of 512. To avoid reusing dissimilar action-KV, AKR partitions each user history into non-overlapping windows of size $W$ and performs reuse independently within each window. Increasing $W$ exposes more reuse opportunities but may reduce accuracy by allowing more distant action-KV to share the same anchor. We therefore set $W=64$ by default based on the accuracy--throughput trade-off evaluated in Section~\ref{sec:ar_sensitivity}.



\noindent\textbf{Frequency-Based Action Selection and Compression.}
AKR exploits the highly skewed action-frequency distribution to maximize action-KV compression. As shown in Fig.~\ref{fig:kuairand-1k}(b), action access frequencies are highly skewed: the three most frequent action types account for over $95\%$ of action positions on KuaiRand-1K. Consequently, these frequent actions generate many action-KV of the same action type, making it more likely to find highly similar action-KV that can share an anchor. AKR therefore selects the Top-$M$ most frequent actions within each local window. For each selected action, it retains one corresponding action-KV as an anchor and replaces the remaining action-KV of the same action with lightweight indices to the anchor. Action-KV belonging to unselected actions are stored in full. Since these actions occur infrequently, their contribution to the overall action-KV storage remains small. Note that $M$ is a critical parameter that affects both accuracy and performance. We use $M=4$, as evaluated in Section~\ref{sec:ar_sensitivity}.

\begin{figure}[t]
    \centering
    \includegraphics[width=0.4\textwidth]{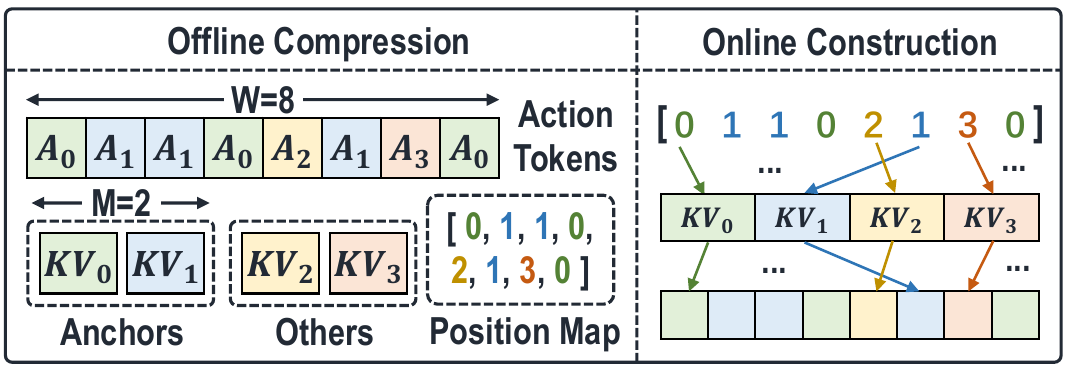}
    \caption{Example of AKR within a local window ($W=8$, $M=2$), showing action-KV reuse and online reconstruction.}
    \label{fig:ar_overview}
\end{figure}

Fig.~\ref{fig:ar_overview} illustrates an example with four actions and eight action-KV in a local window with $W=8$. Among them, $A_0$ and $A_1$ are the two most frequent action types ($M=2$), each appearing three times, while $A_2$ and $A_3$ appear only once. Therefore, AKR retains only one action-KV for each of $A_0$ and $A_1$ as an anchor and represents others with only indices pointing to this anchor. In contrast, the action-KV of $A_2$ and $A_3$ are stored in full.

\noindent\textbf{Online Reconstruction.}
During inference, AKR reconstructs the complete action-KV sequence using an address list and a position map. For the example in Fig.~\ref{fig:ar_overview}, only four of the eight action-KV are physically stored, resulting in an address list \([\mathrm{Addr}(KV_0), \mathrm{Addr}(KV_1), \mathrm{Addr}(KV_2), \mathrm{Addr}(KV_3)]\). The position map \([0,1,1,0,2,1,3,0]\) maps each logical action position to its corresponding stored action-KV. AKR therefore serves eight logical action-KV positions with only four physical action-KV reads.





\subsection{Theoretical KV-Access Benefit}
\label{sec:ar_speedup}

Consider a local window containing $W$ actions. Without AKR, GR stores $W$ item-KV and $W$ action-KV, resulting in $2W$ physical history KV entries. Let $D$ denote the number of redundant action-KV eliminated by AKR. The compact history therefore contains $2W-D$ physical KV entries.
With $W=64$ and $D=56$, AKR achieves a $43.75\%$ KV reduction and an ideal KV-access speedup of $\frac{64\times 2}{64\times 2-56}\approx1.78\times$.



\section{\method System}
\label{sec:method_system}

\begin{figure*}[t]
    \centering
    \includegraphics[width=0.7\textwidth]{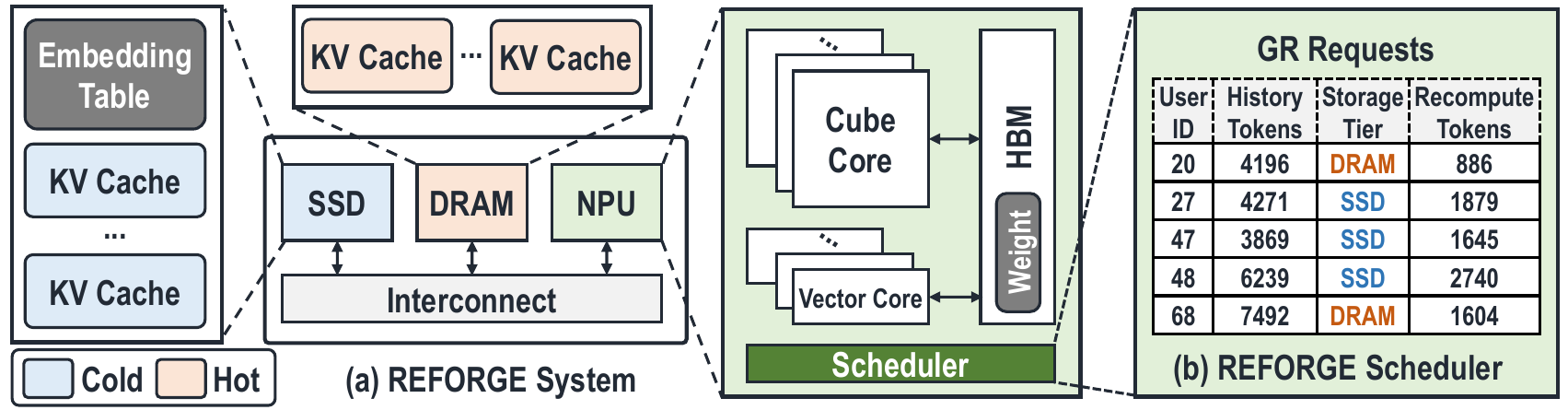}
    \caption{(a) Overview of REFORGE system and (b) REFORGE scheduler for item-KV management.}
    \label{fig:sys_overview}
\end{figure*}

In this section, we present \method, a serving system tailored to efficient long-history GR inference. \method builds on two insights. First, hybrid item-KV management can balance memory traffic and NPU computation to reduce serving latency. Second, area-constrained Cube/Vector reconfiguration can bring the NPU closer to GR's workload-specific execution sweet point.

\subsection{System Overview}
\label{sec:system_overview}

Following prior DLRM systems that use heterogeneous memory and storage to support large embedding tables~\cite{recommend4}, \method integrates an NPU with HBM, DRAM, and SSD, as shown in Fig.~\ref{fig:sys_overview}(a). This hierarchy allows \method to place different data types according to their capacity and access characteristics. GR weights are compact and shared across requests, so \method accommodates them in HBM. In contrast, the embedding table contains millions to billions of entries and is too large to fit entirely in either HBM or DRAM; \method therefore stores it in SSD. The action-KV and item-KV pose a more challenging placement problem. Their capacity can exceed both HBM and DRAM as the number of users grows. Unlike embeddings, action-KV and item-KV are repeatedly accessed during inference, making SSD-only placement prohibitively expensive. Meanwhile, KV access frequencies vary significantly across users. \method therefore distributes KV across DRAM and SSD according to user activity, as detailed in Section~\ref{sec:item_kv_placement}.


\subsection{Adaptive Item-KV Management}\label{sec:adaptive_kv_scheduling}

After the proposed AKR algorithm reduces redundant action-KV, item-KV still requires substantial memory transfers. Since the KV footprint can exceed DRAM capacity at large user scales, \method first exploits user activity to place frequently accessed KV in DRAM and colder KV in SSD, as described in Section~\ref{sec:item_kv_placement}. However, KV placement alone cannot fully eliminate the large item-KV traffic, which can still leave the NPU underutilized. \method therefore selectively recomputes item-KV to trade memory accesses for otherwise-idle NPU computation (Section~\ref{sec:cost_aware_scheduling}). Importantly, KV placement and recomputation are tightly coupled. The storage tier determines the cost of fetching item-KV and thus how much recomputation is beneficial, while the recomputation proportion determines the remaining KV footprint and therefore affects KV placement. \method jointly coordinates these two decisions to minimize serving latency.

\subsubsection{User-Activity-Aware KV Placement}
\label{sec:item_kv_placement}

Since DRAM cannot accommodate the KV of all users, \method prioritizes its limited capacity for users whose KV are more likely to be accessed. We observe strong temporal locality in recommendation requests: users that are frequently requested in a recent time window are more likely to receive subsequent requests. Keeping their KV in DRAM therefore avoids more expensive SSD accesses and provides greater performance benefit than caching infrequently requested users.

\method determines the KV placement priority offline from recent request history. Specifically, it ranks users in descending order of request frequency and preferentially places higher-ranked users in DRAM until the available capacity is exhausted; the remaining users are assigned to SSD. During online serving, \method uses the user ID to query a lightweight index that records the assigned storage tier and data addresses, allowing each request to directly retrieve its data from DRAM or SSD.

However, simply allocating DRAM based on user activity may waste its limited capacity because item-KV selected for online recomputation no longer needs to be stored. KV placement and recomputation are therefore coupled: placement determines the cost of fetching item-KV, while recomputation determines the remaining KV footprint. Section~\ref{sec:cost_aware_scheduling} jointly coordinates these decisions by adapting the recomputation amount to the assigned storage tier.

\begin{table}[t]
\centering
\caption{Notation used in the item-KV cost model.}
\label{tab:cost_model_notation}
\resizebox{\columnwidth}{!}{%
\begin{tabular}{cccc}
\toprule
Symbol & Description & Symbol & Description \\
\midrule
$S$ & Original history token number & $k$ & Recomputed item-KV number \\
$S_i$ & Item-KV number after AKR & $C$ & Candidate number \\
$S_a$ & Action-KV number after AKR & $H$ & Hidden dimension \\
$S_h$ & KV number after AKR, $S_i+S_a$ & $L$ & GR layer number \\
$s$ & Bytes per element & $B_{\mathrm{kv}}$ & Current-tier KV bandwidth \\
$B_{\mathrm{emb}}$ & Embedding read bandwidth & $B_{\mathrm{core}}$ & HBM-to-core bandwidth \\
$F_{\mathrm{cube}}$ & Effective Cube throughput & $F_{\mathrm{vec}}$ & Effective Vector throughput \\
\bottomrule
\end{tabular}%
}
\end{table}

\subsubsection{Storage-Aware Item-KV Recomputation}
\label{sec:cost_aware_scheduling}

Although user-activity-aware KV placement reduces expensive SSD accesses, a large amount of item-KV must still be fetched from the assigned storage tier per request, leaving the NPU underutilized. \method therefore selectively recomputes item-KV on the NPU, trading memory accesses for otherwise-idle computation. Considering that the optimal recomputation ratio depends on whether the user's KV resides in DRAM or SSD, \method introduces a storage-aware cost model. 

For a user assigned to a given storage tier, \method evaluates each candidate recomputation item-KV number ($k$), where $k$ item-KV are regenerated on the NPU and the remaining item-KV are fetched from memory. Increasing $k$ reduces remote KV traffic but introduces additional NPU computation and requires accessing the corresponding embedding table. \method models these costs to identify the value of $k$ that minimizes the critical-path latency. Table~\ref{tab:cost_model_notation} summarizes the notation used in the model.

For a given $k$, \method recomputes the first $k$ item-KV and fetches the remaining $S_i-k$ item-KV and all $S_a$ action-KV for each layer. Each KV contains one K vector and one V vector, each with $H$ elements. \method also reads the embedding vectors of the first $k$ item-KV once from the assigned storage tier. The data-access time is estimated as

\begin{equation}
T_{\mathrm{mem}}(k)
=
\frac{
2L\left[S_a+(S_i-k)\right]Hs
}{
B_{\mathrm{kv}}
}
+
\frac{
kHs
}{
B_{\mathrm{emb}}
}.
\label{eq:kv_mem_cost}
\end{equation}

The first term models the KV traffic across all $L$ layers, while the second models the one-time embedding access.

NPU execution time consists of Cube computation, Vector computation, and data movement between HBM and the NPU cores. Cube cores execute the projection and attention GEMMs for the candidates and recomputed items. Under the interleaved item-action sequence, the first $k$ items produce $k^2$ causal-attention scores, yielding

\begin{equation}
T_{\mathrm{cube}}(k)
=
\frac{
L\left[
8CH^2
+4CSH
+8kH^2
+4k^2H
\right]
}{
F_{\mathrm{cube}}
}.
\label{eq:cube_cost}
\end{equation}

Vector cores execute score-wise operations, including relative attention bias addition and SiLU, as well as pointwise transformation. Their execution time is

\begin{equation}
T_{\mathrm{vec}}(k)
=
\frac{
L\left[
2(CS+k^2)
+2(C+k)H
\right]
}
{
F_{\mathrm{vec}}
}.
\label{eq:vector_cost}
\end{equation}

The corresponding HBM-to-core data-movement time is estimated as

\begin{equation}
T_{\mathrm{core}}(k)
=
\frac{
Ls\left[
(C+k)H
+2S_hH
+4kH
\right]
}{
B_{\mathrm{core}}
}.
\label{eq:core_cost}
\end{equation}

In \(T_{\mathrm{cube}}\), the first two terms capture candidate projection and candidate-to-history attention, while the remaining terms capture projection and causal attention for the recomputed item-KV. In \(T_{\mathrm{vec}}\), the two terms correspond to score-wise and token-wise Vector operations, respectively. Since Cube and Vector operations within each GR layer are data-dependent and cannot overlap, the total NPU execution time is

\begin{equation}
T_{\mathrm{npu}}(k)
=
T_{\mathrm{cube}}(k)
+
T_{\mathrm{vec}}(k)
+
T_{\mathrm{core}}(k).
\label{eq:npu_cost}
\end{equation}

Across GR layers, remote memory access and NPU execution use independent components and can be pipelined. \method therefore estimates the critical-path latency and selects the optimal recomputation amount as

\begin{equation}
\begin{aligned}
T(k)
&=
\max\left(
T_{\mathrm{mem}}(k),
T_{\mathrm{npu}}(k)
\right),\\
k
&=
\arg\min_{0\leq k\leq S_i} T(k).
\end{aligned}
\label{eq:optimal_k}
\end{equation}

Since $T_{\mathrm{mem}}(k)$ decreases linearly and $T_{\mathrm{npu}}(k)$ increases quadratically, \method obtains $k$ by solving $T_{\mathrm{mem}}(k)=T_{\mathrm{npu}}(k)$. 
This calculation is performed offline for each user, and the nearest valid integer is selected as the recompute token number.

To apply this offline decision during online serving, \method maintains a per-user entry in the NPU scheduler, as shown in Fig.~\ref{fig:sys_overview}(b). Each entry is indexed by user ID and records the history token number, assigned storage tier, and recompute token number $k$. The scheduler uses this information to fetch the remaining item-KV from the assigned storage tier and recompute the first $k$ item-KV on the NPU.

The recomputation decision also creates an opportunity to improve the user-activity-aware KV placement in Section~\ref{sec:item_kv_placement}. Since the recomputed item-KV no longer need to be stored, \method releases their DRAM space and uses the freed capacity to accommodate additional users that were initially placed in SSD. Because the storage tier of these users changes, \method reruns the cost model only for them and updates their recomputation ratio $k$ accordingly. In this way, \method converts the storage savings enabled by recomputation into a larger DRAM-resident hot-user set, further reducing expensive SSD accesses.

\subsubsection{Embedding Access Optimization}
\label{sec:reordered_embedding}

Recomputing item-KV requires accessing the corresponding embedding vectors. Since the global embedding table resides in SSD and the selected embedding IDs are scattered across the table, directly retrieving these embeddings can incur many small and irregular SSD reads. \method eliminates this overhead by organizing the embeddings required for recomputation into a contiguous per-user region.

After $k$ is determined offline, \method locates the required embeddings and duplicates them into consecutive physical addresses. During inference, these embeddings can therefore be retrieved with a sequential access rather than multiple scattered SSD reads. Only embeddings required for recomputation are duplicated, limiting the additional storage overhead. Specifically, one duplicated embedding occupies \(Hs\) bytes, whereas storing its corresponding K and V across \(L\) GR layers requires \(2LHs\) bytes. Thus, embedding duplication incurs only \(1/(2L)\) of the storage required by the corresponding item-KV, which is \(1/24\) for \(L=12\).

\begin{table}[t]
\centering
\caption{NPU configuration variables and search ranges.}
\label{tab:npu_design_constraints}
\resizebox{\columnwidth}{!}{%
\begin{tabular}{ccc}
\toprule
Parameter & Variable & Search Range \\
\midrule
Number of Cube cores
& $N_c$
& $N_c \in \{1,2,\ldots,64\}$ \\
Number of Vector cores
& $N_v$
& $N_v \in \{1,2,\ldots,128\}$ \\
Vector width
& $W_v$
& $W_v \in \{1024,2048,\ldots,16384\}$ \\
\bottomrule
\end{tabular}%
}
\end{table}

\subsection{NPU Configuration}
\label{sec:npu_configuration}

With adaptive item-KV management reducing item-KV access overheads, GR-specific Vector operations emerge as the primary remaining bottleneck. Unlike Transformer-based LLMs, whose execution is dominated by GEMM-heavy projection and FFN layers, GR models remove the FFN and therefore expose a much higher relative cost of Vector operations. Existing GEMM-centric NPUs nevertheless allocate most compute resources to Cube cores. 
As shown in Table~\ref{tab:npu_cube_vector}, this fixed Cube/Vector organization yields a low $R$ for GR, leaving the Cube resources underutilized. 
\method addresses this problem by reconfiguring Cube and Vector resources.



To move $R$ toward 1 while limiting hardware changes, \method reconfigures
three architectural parameters: the number of Cube cores $N_c$, the number of Vector cores $N_v$, and the Vector width $W_v$. Table~\ref{tab:npu_design_constraints} summarizes their search ranges. The on-chip buffers and memory hierarchy remain unchanged. Cube cores require more buffer capacity than Vector cores to stage matrix operands and intermediate results. Since the explored configurations replace part of the Cube resources with Vector resources, their buffer requirements do not exceed those of the baseline NPU. Thus, \method can optimize the Cube/Vector configuration without modifying the surrounding memory system.

Let $A_c$ and $P_c$ denote the area and power of a Cube core, and let $A_v(W_v)$ and $P_v(W_v)$ denote those of a Vector core with width $W_v$. Given the baseline compute-unit budgets $A_{\mathrm{base}}$ and $P_{\mathrm{base}}$, \method searches for the feasible configuration whose $R$ is closest to 1:

\begin{equation}
\begin{gathered}
\min_{N_c,N_v,W_v}
\left|R(N_c,N_v,W_v)-1\right| \\
\mathrm{s.t.}\quad
\begin{cases}
N_c A_c + N_v A_v(W_v) \leq A_{\mathrm{base}},\\
N_c P_c + N_v P_v(W_v) \leq P_{\mathrm{base}}.
\end{cases}
\end{gathered}
\label{eq:architecture_budget}
\end{equation}

\method exhaustively enumerates the design space and removes configurations that violate either budget. For each feasible configuration, it applies the cost model in Section~\ref{sec:cost_aware_scheduling} to determine the item-KV recomputation policy and estimate the Cube and Vector cycles for every request. It then takes the geometric mean of the Cube and Vector cycles over the complete trace and uses these values to compute $R$. Finally, \method selects the configuration whose $R$ is closest to 1. Since the exploration involves only lightweight arithmetic, it incurs negligible offline overhead.

\section{Evaluation}
\subsection{Experimental Methodology}
\label{sec:experimental_methodology}

\noindent\textbf{Models and Datasets.}
We use HSTU~\cite{GRHSTU} as the representative GR model and evaluate three configurations, HSTU-small, HSTU-middle, and HSTU-large, which differ in number of layers and hidden dimension. Table~\ref{tab:hstu_config} (top) summarizes the model configurations.

We evaluate \method on MovieLens-20M~\cite{movielens} and KuaiRand-1K~\cite{kuairand}. MovieLens-20M is a classic benchmark for movie recommendation based on user ratings, whereas KuaiRand-1K is a recommendation trace collected from a short-video platform and records user feedback such as views and likes. Table~\ref{tab:dataset_statistics} (bottom) summarizes their statistics.



\begin{table}[t]
\centering
\caption{HSTU model configurations (top) and dataset statistics (bottom). Parameter counts exclude embedding tables.}
\label{tab:hstu_config}
\label{tab:dataset_statistics}

\resizebox{\columnwidth}{!}{%
\begin{tabular}{ccccc}
\toprule
Model & \# Layers & Dim. & \# Parameters & KV/1K Tokens \\
\midrule
HSTU-small  & 4  & 256  & 1.32M  & 4~MB  \\
HSTU-middle & 8  & 512  & 10.51M & 16~MB \\
HSTU-large  & 12 & 1024 & 62.98M & 48~MB \\
\bottomrule
\end{tabular}%
}

\par\vspace{4pt}

\resizebox{\columnwidth}{!}{%
\begin{tabular}{ccccc}
\toprule
Dataset & \# Users & \# Items & \# Actions & \# Interactions \\
\midrule
KuaiRand-1K   & 1,000   & 4,369,953 & 8  & 11,713,045 \\
MovieLens-20M & 138,493 & 27,278    & 11 & 20,000,263 \\
\bottomrule
\end{tabular}%
}
\end{table}

\noindent\textbf{Experiment Setup.}
We develop an in-house C++ simulator that integrates an NPU model with a multi-tier memory system. 
We model the NPU using the TPUv4-based model in ONNXim~\cite{onnxim}.
We use Ramulator2~\cite{ramulator2} to model HBM and DRAM, and FEMU~\cite{femu} to model SSD. The simulator jointly models operator execution on the NPU and data accesses across HBM, DRAM, and SSD, enabling a fine-grained evaluation of \method's system and architectural optimizations.

We estimate the area and power of the Cube and Vector units using published data from a commercial 7~nm NPU~\cite{Ascend}. Based on these estimates, we construct four baseline NPU configurations that cover different levels of compute throughput and HBM bandwidth. For each baseline, we derive its \method counterpart by reallocating resources between the Cube and Vector units while keeping both area and power within the original hardware budgets (Section~\ref{sec:npu_configuration}). 
Consistent with prior large-scale recommendation systems~\cite{rmssd,recssd}, we set the DRAM capacity to 128~GB and assume sufficient SSD capacity for all remaining data. Accordingly, we use DRAM and SSD bandwidths of 51.2~GB/s and 14~GB/s, respectively.
Table~\ref{tab:hardware_config} summarizes the resulting hardware configurations.

\noindent\textbf{Baselines.}
We compare \method against two representative GR serving paradigms. (1) \emph{Full KV Cache (CA)}, represented by OneTrans and MTServe~\cite{GROneTrans,GRMTServe}, precomputes the complete history KV for every user. 
CA uses a least recently used (LRU) policy adapted from MTServe~\cite{GRMTServe}, initially storing all KV in SSD and using DRAM to cache recently accessed KV.
(2) \emph{Full Recompute (RE)}, represented by HSTU and OneRec~\cite{GRHSTU,GROneRec}, stores no history KV. For each request, RE retrieves the embeddings referenced by the user's history tokens from the SSD-resident embedding table and recomputes the complete history KV online.

We evaluate CA, RE, and \method on four NPU platforms: Ascend NPU1, Ascend NPU2, Ascend NPU3, and MTIA 2i. On each platform, CA and RE use the baseline Cube/Vector configuration in Table~\ref{tab:hardware_config}, while \method is evaluated on both the baseline and its GR-oriented reconfiguration. The two configurations use the same area and power budgets, allowing us to separate the benefits of KV management from those of NPU reconfiguration.

\begin{table}[t]
\centering
\renewcommand{\arraystretch}{0.85}
\caption{Effect of AKR on ranking accuracy and normalized KV access (NKV).}
\label{tab:ar_accuracy_nkv}
\resizebox{\columnwidth}{!}{%
\begin{tabular}{ccccc}
\toprule
Dataset & Model & AKR & AUC $\uparrow$ & NKV $\downarrow$ \\
\midrule
\multirow{6}{*}{KuaiRand-1K}
& \multirow{2}{*}{HSTU-small}
& Off & 0.659579 & 1.000000 \\
& & On & 0.657711 & 0.516213 \\
\cmidrule{2-5}
& \multirow{2}{*}{HSTU-middle}
& Off & 0.673809 & 1.000000 \\
& & On & 0.673416 & 0.516460 \\
\cmidrule{2-5}
& \multirow{2}{*}{HSTU-large}
& Off & 0.698022 & 1.000000 \\
& & On & 0.691697 & 0.526677 \\
\midrule
\multirow{6}{*}{MovieLens-20M}
& \multirow{2}{*}{HSTU-small}
& Off & 0.782854 & 1.000000 \\
& & On & 0.778551 & 0.617011 \\
\cmidrule{2-5}
& \multirow{2}{*}{HSTU-middle}
& Off & 0.782328 & 1.000000 \\
& & On & 0.774358 & 0.603561 \\
\cmidrule{2-5}
& \multirow{2}{*}{HSTU-large}
& Off & 0.751251 & 1.000000 \\
& & On & 0.751083 & 0.603960 \\
\bottomrule
\end{tabular}%
}
\end{table}

\subsection{Algorithm Evaluation}
\label{sec:algorithm_evaluation}

We evaluate whether action-KV reuse (AKR) reduces history-KV accesses while preserving ranking accuracy. We train HSTU-small, HSTU-middle, and HSTU-large on KuaiRand-1K and MovieLens-20M for 1,000 epochs using the reference setting~\cite{GRHSTU,recsysExample}. Each checkpoint is evaluated with AKR disabled and enabled under otherwise identical settings. We report AUC for ranking accuracy and normalized KV access (NKV), defined as the number of physical history-KV entries accessed with AKR normalized to that without AKR.

Table~\ref{tab:ar_accuracy_nkv} shows that AKR consistently reduces history-KV accesses across both datasets and all model sizes. On KuaiRand-1K, AKR reduces the average NKV to 0.5198, corresponding to 48.02\% fewer accesses, with an average absolute AUC decrease of 0.002862. On MovieLens-20M, it reduces the average NKV to 0.6082, corresponding to 39.18\% fewer accesses, with an average absolute AUC decrease of 0.004147. Overall, AKR eliminates 39.18\%--48.02\% of history-KV accesses while incurring only negligible AUC decrease.

\begin{table*}[t]
\centering
\caption{Modeled baseline and \method NPU configurations. Vector width is reported in bits per core, and throughput in chip-level BF16 TFLOPS. Parentheses show changes from the corresponding baseline. Area and power include only the Cube and Vector units; boldface marks higher throughput or lower area and power.}
\label{tab:hardware_config}
\resizebox{\textwidth}{!}{%
\begin{tabular}{c*{8}{c}}
\toprule
& \multicolumn{2}{c}{Ascend NPU1}
& \multicolumn{2}{c}{Ascend NPU2}
& \multicolumn{2}{c}{Ascend NPU3}
& \multicolumn{2}{c}{MTIA 2i} \\
\cmidrule(lr){2-3}
\cmidrule(lr){4-5}
\cmidrule(lr){6-7}
\cmidrule(lr){8-9}
Configuration
& Baseline & \method
& Baseline & \method
& Baseline & \method
& Baseline & \method \\
\midrule
Bandwidth
& \multicolumn{2}{c}{1,228.8~GB/s}
& \multicolumn{2}{c}{1,600~GB/s}
& \multicolumn{2}{c}{3,200~GB/s}
& \multicolumn{2}{c}{204.8~GB/s} \\

Frequency
& \multicolumn{2}{c}{1.0~GHz}
& \multicolumn{2}{c}{1.8~GHz}
& \multicolumn{2}{c}{1.8~GHz}
& \multicolumn{2}{c}{1.35~GHz} \\

\midrule
\# Cube Cores
& 32 & 22
& 24 & 14
& 48 & 26
& 16 & 9 \\

\# Vector Cores
& 32 & 22
& 48 & 28
& 96 & 39
& 16 & 9 \\

Vector Width
& 2,048 & 6,144
& 2,048 & 6,144
& 2,048 & 9,216
& 2,048 & 8,192 \\

\midrule
Cube TFLOPS
& \textbf{256.0 (=0.00\%)}
& 176.0 (-31.25\%)
& \textbf{353.9 (=0.00\%)}
& 206.4 (-41.67\%)
& \textbf{707.8 (=0.00\%)}
& 383.4 (-45.83\%)
& \textbf{177.0 (=0.00\%)}
& 99.6 (-43.75\%) \\

Vector TFLOPS
& 8.19 (=0.00\%)
& \textbf{16.89 (+106.25\%)}
& 22.12 (=0.00\%)
& \textbf{38.71 (+75.00\%)}
& 44.24 (=0.00\%)
& \textbf{80.88 (+82.81\%)}
& 5.50 (=0.00\%)
& \textbf{12.38 (+125.00\%)} \\

\midrule
Area (mm$^2$)
& 104.64 (=0.00\%)
& \textbf{102.74 (-1.82\%)}
& 95.28 (=0.00\%)
& \textbf{94.78 (-0.52\%)}
& 190.56 (=0.00\%)
& \textbf{189.67 (-0.47\%)}
& 52.32 (=0.00\%)
& \textbf{48.33 (-7.63\%)} \\

Power (W)
& 114.88 (=0.00\%)
& \textbf{99.22 (-13.63\%)}
& 97.20 (=0.00\%)
& \textbf{82.46 (-15.16\%)}
& 194.40 (=0.00\%)
& \textbf{162.11 (-16.61\%)}
& 57.44 (=0.00\%)
& \textbf{44.73 (-22.13\%)} \\
\bottomrule
\end{tabular}%
}
\end{table*}

\begin{figure*}[t]
    \centering
    \includegraphics[width=\textwidth]{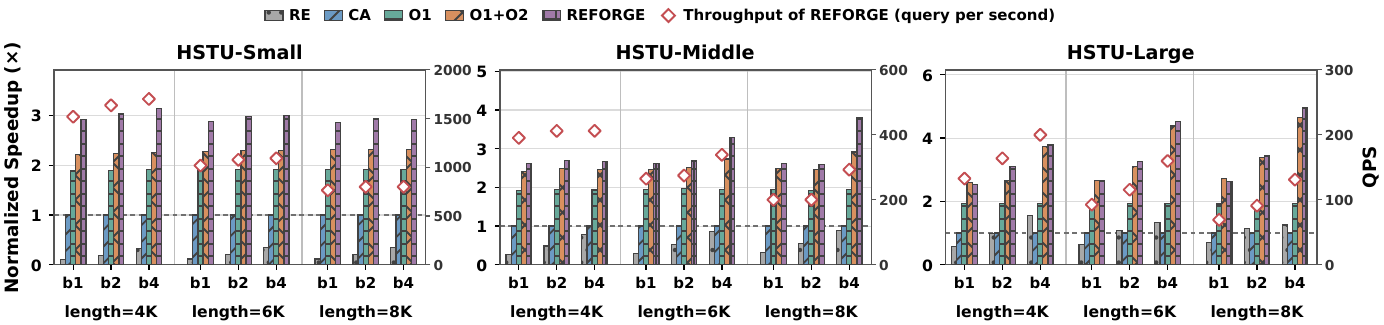}
    \caption{End-to-end serving throughput on Ascend NPU1 across HSTU model sizes, history lengths, and batch sizes. Bars show speedup normalized to CA, while diamonds report the absolute QPS of REFORGE.}
    \label{fig:sys_throughput}
\end{figure*}

\subsection{Efficiency Evaluation}
\label{sec:efficiency_evaluation}

\subsubsection{Overall System Throughput}
\label{sec:overall_system_performance}

We evaluate serving throughput on Ascend NPU1 across 27 workload configurations, covering HSTU-small, HSTU-middle, and HSTU-large; history lengths of 4K, 6K, and 8K tokens; and batch sizes of 1, 2, and 4. Each request ranks 128 candidates. We sample user histories from KuaiRand-1K and scale the user population to 100K while preserving its original activity distribution. To isolate the contribution of each component, we evaluate three incremental variants on CA: \emph{O1} enables action-KV reuse from Section~\ref{sec:action_reuse}; \emph{O1+O2} further enables adaptive item-KV management from Section~\ref{sec:adaptive_kv_scheduling}; and \emph{\method} additionally uses the GR-oriented NPU configuration from Section~\ref{sec:npu_configuration}.

Fig.~\ref{fig:sys_throughput} compares the serving throughput of RE, CA, O1, O1+O2, and \method. Across all workloads, RE achieves only $0.460\times$ the geometric-mean throughput of CA because it reconstructs the complete history-KV online. CA eliminates this computation, but transferring the full history-KV from storage incurs substantial overhead and can make CA slower than RE on some HSTU-large workloads. O1 reduces redundant action-KV storage and accesses, yielding a $1.929\times$ geometric-mean speedup over CA. O1+O2 further balances item-KV transfer and recomputation, increasing the speedup to $2.659\times$. With its GR-oriented Cube/Vector configuration, \method raises the speedup to $3.035\times$. Under a latency-sensitive HSTU-large workload with 8K history tokens and a batch size of 1, \method improves throughput from 26.33 to 69.11 QPS, a $2.625\times$ speedup. These gains are achieved with 1.82\% less compute-unit area and 13.63\% lower power than the Ascend NPU1 baseline, demonstrating higher serving performance at lower hardware cost.

\begin{figure*}[t]
    \centering
    \includegraphics[width=\textwidth]{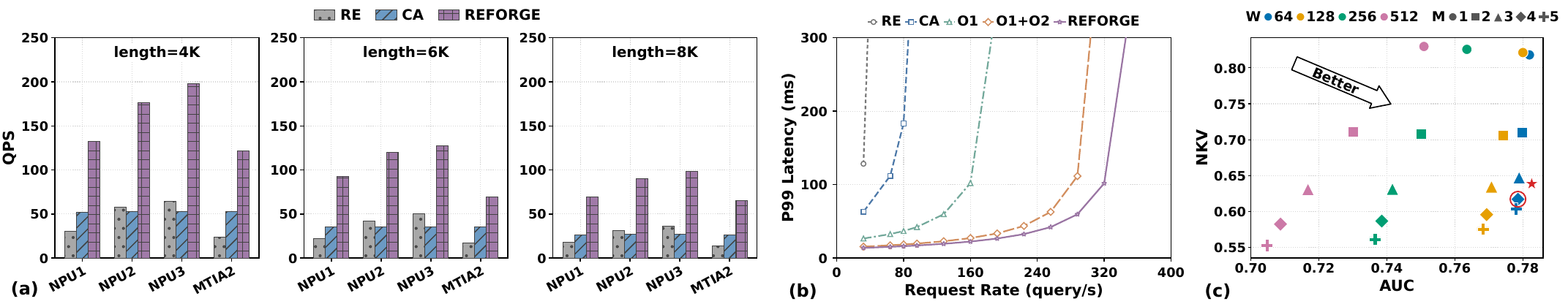}
    \caption{
    (a) Serving throughput of HSTU-large across four NPUs and three
    history lengths at batch size 1.
    (b) P99 latency under increasing request rates on Ascend NPU3 for
    HSTU-middle with 6K history tokens.
    (c) AUC--NKV trade-off of action-KV reuse for HSTU-small on MovieLens-20M, where
    the red circle highlights the default configuration.
    }
    \label{fig:combined_npu_p99_auc}
\end{figure*}


\subsubsection{Scalability Across NPU Configurations}
\label{sec:npu_scalability}

Following the setup in Section~\ref{sec:overall_system_performance}, we evaluate HSTU-large on Ascend NPU1, Ascend NPU2, Ascend NPU3, and MTIA 2i. Fig.~\ref{fig:combined_npu_p99_auc}(a) reports QPS for 4K, 6K, and 8K history tokens at a batch size of 1. CA benefits little from more capable NPUs because history-KV transfer remains on the critical path, whereas RE scales more effectively as higher compute throughput accelerates full recomputation. In contrast, \method consistently outperforms CA across all four platforms, achieving geometric-mean speedups of 2.604$\times$, 3.351$\times$, 3.656$\times$, and 2.252$\times$ on Ascend NPU1, Ascend NPU2, Ascend NPU3, and MTIA 2i, respectively. These results demonstrate that \method generalizes across NPUs with different compute and memory capabilities, while effectively translating increased NPU capability into higher serving throughput.


\subsubsection{Tail Latency in Serving}
\label{sec:tail_latency}

We evaluate HSTU-middle with 6K history tokens under increasing request rates. As shown in Fig.~\ref{fig:combined_npu_p99_auc}(b), P99 latency grows gradually at low request rates and rises rapidly as each method approaches saturation. Under a 200~ms P99 latency SLO, RE and CA sustain only about 45 and 82 queries/s, respectively. O1 increases the sustainable request rate to 182 queries/s, while O1+O2 further raises it to 306 queries/s. By combining both optimizations with the GR-oriented NPU configuration, \method sustains 342 queries/s. These results show that \method translates its throughput gains into substantially higher SLO-compliant serving capacity.

\subsection{Detailed Analysis}
\label{sec:detailed_analysis}

We next analyze the key design choices behind O1 and O2.

\subsubsection{O1 Parameter Trade-off}
\label{sec:ar_sensitivity}


The window size $W$ and the number of most frequent actions retained $M$ jointly determine the accuracy--throughput trade-off of O1. We evaluate all combinations of $W \in \{64, 128, 256, 512\}$ and $M \in \{1, 2, 3, 4, 5\}$ on MovieLens-20M. As shown in Fig.~\ref{fig:combined_npu_p99_auc}(c), increasing either parameter exposes more action-KV reuse opportunities, but can also introduce reuse among less similar actions, potentially degrading ranking accuracy.

We select $W=64$ and $M=4$ as the default configuration. It achieves an NKV of 0.6170 while incurring an absolute AUC reduction of only 0.004303, providing a favorable balance between throughput and ranking accuracy.


\begin{figure}[t]
    \centering
    \includegraphics[width=\columnwidth]{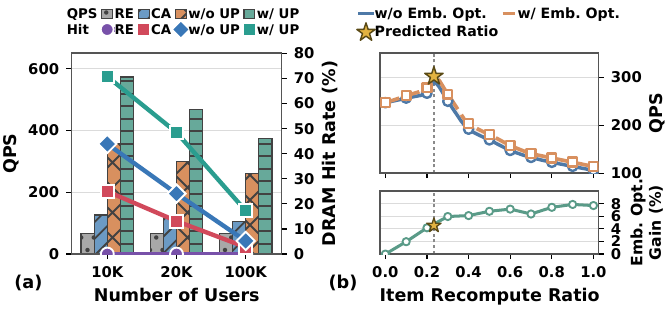}
    \caption{
    Evaluation of HSTU-middle with 6K history tokens and batch size 1 on Ascend NPU3.
    (a) Effect of user-activity-aware KV placement (UP) on QPS and DRAM hit rate under a 128~GB DRAM budget.
    (b) QPS across item-KV recomputation ratios with and without embedding access optimization, evaluated only for users whose item-KV resides in SSD. Stars mark the cost-model-selected ratio.
    }
    \label{fig:up_recompute_ratio}
\end{figure}

\subsubsection{Analysis of O2}
\label{sec:ir_effectiveness}

We evaluate the two key components of O2: user-activity-aware KV placement (UP) and storage-aware item-KV recomputation. As part of the recomputation analysis, we also quantify the benefit of embedding access optimization described in Section~\ref{sec:reordered_embedding}.

\noindent\textbf{User-activity-aware KV placement.}
Fig.~\ref{fig:up_recompute_ratio}(a) compares RE, CA, and \method with LRU placement (w/o UP) or user-activity-aware placement (w/ UP) across different user populations. Both \method variants use action-KV reuse and item-KV recomputation. Action-KV reuse reduces the per-user KV footprint, allowing even the LRU variant to fit more users' KV in DRAM and achieve a higher hit rate than CA. 
However, LRU cannot guarantee a fixed storage tier for each user's KV, so it must retain the maximum amount of item-KV required across tiers.
UP instead couples placement with recomputation, prioritizing frequently requested users in DRAM and adapting each user's recomputation ratio and stored KV to its assigned tier. With 100K users, UP increases the DRAM hit rate from 5.22\% to 17.23\% and throughput from 256.97 to 373.99 QPS. Across all evaluated populations, both \method variants outperform RE and CA in QPS, with UP consistently achieving the highest hit rate and throughput.


\noindent\textbf{Storage-aware item-KV recomputation.}
Fig.~\ref{fig:up_recompute_ratio}(b) compares QPS across recomputation ratios, with and without Embedding Access Optimization. QPS initially increases as the reduction in item-KV traffic outweighs the added computation, but decreases once NPU computation becomes dominant. Based on this trade-off, the cost model selects a ratio of 0.233. With Embedding Access Optimization enabled, this ratio achieves 301.8 QPS, outperforming the best evaluated fixed ratio of 0.2 at 277.6 QPS by 8.70\%. This demonstrates the benefit of selecting the recomputation ratio through cost modeling rather than a fixed grid. At the same selected ratio, Embedding Access Optimization increases throughput from 288.7 to 301.8 QPS, a 4.52\% improvement, by converting scattered SSD embedding accesses into contiguous reads.


\section{Conclusion}
In this paper, we present \method, an efficient serving system for long-history GR inference. \method exploits the heterogeneous structure of the GR history KV cache by reusing action-KV within each user history and coordinating user-activity-aware placement with selective recomputation for item-KV. It further reconfigures Cube and Vector resources under fixed area and power budgets to better match GR-specific computation. Evaluations on real-world recommendation datasets show that \method improves serving throughput by an average of $3.035\times$ over full KV caching with negligible accuracy loss.


\bibliographystyle{ACM-Reference-Format}
\bibliography{Reference}

@misc{recommend1,
      title={Pixie: A System for Recommending 3+ Billion Items to 200+ Million Users in Real-Time}, 
      author={Chantat Eksombatchai and Pranav Jindal and Jerry Zitao Liu and Yuchen Liu and Rahul Sharma and Charles Sugnet and Mark Ulrich and Jure Leskovec},
      year={2017},
      eprint={1711.07601},
      archivePrefix={arXiv},
      primaryClass={cs.IR},
      url={https://arxiv.org/abs/1711.07601}, 
}

@inproceedings{recommend2,
author = {Mudigere, Dheevatsa and Hao, Yuchen and Huang, Jianyu and Jia, Zhihao and Tulloch, Andrew and Sridharan, Srinivas and Liu, Xing and Ozdal, Mustafa and Nie, Jade and Park, Jongsoo and Luo, Liang and Yang, Jie (Amy) and Gao, Leon and Ivchenko, Dmytro and Basant, Aarti and Hu, Yuxi and Yang, Jiyan and Ardestani, Ehsan K. and Wang, Xiaodong and Komuravelli, Rakesh and Chu, Ching-Hsiang and Yilmaz, Serhat and Li, Huayu and Qian, Jiyuan and Feng, Zhuobo and Ma, Yinbin and Yang, Junjie and Wen, Ellie and Li, Hong and Yang, Lin and Sun, Chonglin and Zhao, Whitney and Melts, Dimitry and Dhulipala, Krishna and Kishore, KR and Graf, Tyler and Eisenman, Assaf and Matam, Kiran Kumar and Gangidi, Adi and Chen, Guoqiang Jerry and Krishnan, Manoj and Nayak, Avinash and Nair, Krishnakumar and Muthiah, Bharath and khorashadi, Mahmoud and Bhattacharya, Pallab and Lapukhov, Petr and Naumov, Maxim and Mathews, Ajit and Qiao, Lin and Smelyanskiy, Mikhail and Jia, Bill and Rao, Vijay},
title = {Software-hardware co-design for fast and scalable training of deep learning recommendation models},
year = {2022},
isbn = {9781450386104},
publisher = {Association for Computing Machinery},
address = {New York, NY, USA},
url = {https://doi.org/10.1145/3470496.3533727},
doi = {10.1145/3470496.3533727},
booktitle = {Proceedings of the 49th Annual International Symposium on Computer Architecture},
pages = {993–1011},
numpages = {19},
location = {New York, New York},
series = {ISCA '22}
}

@inproceedings{recommend3Youtube,
author = {Davidson, James and Liebald, Benjamin and Liu, Junning and Nandy, Palash and Van Vleet, Taylor and Gargi, Ullas and Gupta, Sujoy and He, Yu and Lambert, Mike and Livingston, Blake and Sampath, Dasarathi},
title = {The YouTube video recommendation system},
year = {2010},
isbn = {9781605589060},
publisher = {Association for Computing Machinery},
address = {New York, NY, USA},
url = {https://doi.org/10.1145/1864708.1864770},
doi = {10.1145/1864708.1864770},
booktitle = {Proceedings of the Fourth ACM Conference on Recommender Systems},
pages = {293–296},
numpages = {4},
location = {Barcelona, Spain},
series = {RecSys '10}
}

@misc{vaswani2023attentionneed,
      title={Attention Is All You Need}, 
      author={Ashish Vaswani and Noam Shazeer and Niki Parmar and Jakob Uszkoreit and Llion Jones and Aidan N. Gomez and Lukasz Kaiser and Illia Polosukhin},
      year={2023},
      eprint={1706.03762},
      archivePrefix={arXiv},
      primaryClass={cs.CL},
      url={https://arxiv.org/abs/1706.03762}, 
}

@inproceedings{GRHSTU,
author = {Zhai, Jiaqi and Liao, Lucy and Liu, Xing and Wang, Yueming and Li, Rui and Cao, Xuan and Gao, Leon and Gong, Zhaojie and Gu, Fangda and He, Jiayuan and Lu, Yinghai and Shi, Yu},
title = {Actions speak louder than words: trillion-parameter sequential transducers for generative recommendations},
year = {2024},
publisher = {JMLR.org},
booktitle = {Proceedings of the 41st International Conference on Machine Learning},
articleno = {2414},
numpages = {26},
location = {Vienna, Austria},
series = {ICML'24}
}

@misc{GROneRec,
      title={OneRec: Unifying Retrieve and Rank with Generative Recommender and Iterative Preference Alignment}, 
      author={Jiaxin Deng and Shiyao Wang and Kuo Cai and Lejian Ren and Qigen Hu and Weifeng Ding and Qiang Luo and Guorui Zhou},
      year={2025},
      eprint={2502.18965},
      archivePrefix={arXiv},
      primaryClass={cs.IR},
      url={https://arxiv.org/abs/2502.18965}, 
}

@inproceedings{GRBAT,
author = {Sun, Jie and Wang, Shaohang and Zhang, Zimo and Liu, Zhengyu and Xu, Yunlong and Sun, Peng and Zhao, Bo and He, Bingsheng and Wu, Fei and Wang, Zeke},
title = {Bat: Efficient Generative Recommender Serving with Bipartite Attention},
year = {2026},
isbn = {9798400723599},
publisher = {Association for Computing Machinery},
address = {New York, NY, USA},
url = {https://doi.org/10.1145/3779212.3790131},
doi = {10.1145/3779212.3790131},
booktitle = {Proceedings of the 31st ACM International Conference on Architectural Support for Programming Languages and Operating Systems, Volume 2},
pages = {223–238},
numpages = {16},
location = {USA},
series = {ASPLOS '26}
}

@inproceedings{GROneTrans,
author = {Zhang, Zhaoqi and Pei, Haolei and Guo, Jun and Wang, Tianyu and Feng, Yufei and Sun, Hui and Liu, Shaowei and Sun, Aixin},
title = {OneTrans: Unified Feature Interaction and Sequence Modeling with One Transformer in Industrial Recommender},
year = {2026},
isbn = {9798400723070},
publisher = {Association for Computing Machinery},
address = {New York, NY, USA},
url = {https://doi.org/10.1145/3774904.3792838},
doi = {10.1145/3774904.3792838},
booktitle = {Proceedings of the ACM Web Conference 2026},
pages = {8162–8170},
numpages = {9},
location = {United Arab Emirates},
series = {WWW '26}
}

@inproceedings{GRLonger,
author = {Chai, Zheng and Ren, Qin and Xiao, Xijun and Yang, Huizhi and Han, Bo and Zhang, Sijun and Chen, Di and Lu, Hui and Zhao, Wenlin and Yu, Lele and Xie, Xionghang and Ren, Shiru and Sun, Xiang and Tan, Yaocheng and Xu, Peng and Zheng, Yuchao and Wu, Di},
title = {LONGER: Scaling Up Long Sequence Modeling in Industrial Recommenders},
year = {2025},
isbn = {9798400713644},
publisher = {Association for Computing Machinery},
address = {New York, NY, USA},
url = {https://doi.org/10.1145/3705328.3748065},
doi = {10.1145/3705328.3748065},
booktitle = {Proceedings of the Nineteenth ACM Conference on Recommender Systems},
pages = {247–256},
numpages = {10},
location = {
},
series = {RecSys '25}
}

@inproceedings{GRMTGR,
author = {Han, Ruidong and Yin, Bin and Chen, Shangyu and Jiang, He and Jiang, Fei and Li, Xiang and Ma, Chi and Huang, Mincong and Li, Xiaoguang and Jing, Chunzhen and Han, Yueming and Zhou, MengLei and Yu, Lei and Liu, Chuan and Lin, Wei},
title = {MTGR: Industrial-Scale Generative Recommendation Framework in Meituan},
year = {2025},
isbn = {9798400720406},
publisher = {Association for Computing Machinery},
address = {New York, NY, USA},
url = {https://doi.org/10.1145/3746252.3761565},
doi = {10.1145/3746252.3761565},
booktitle = {Proceedings of the 34th ACM International Conference on Information and Knowledge Management},
pages = {5731–5738},
numpages = {8},
location = {Seoul, Republic of Korea},
series = {CIKM '25}
}

@misc{GRMTServe,
      title={MTServe: Efficient Serving for Generative Recommendation Models with Hierarchical Caches}, 
      author={Xin Wang and Chi Ma and Shaobin Chen and Pu Wang and Menglei Zhou and Junyi Qiu and Qiaorui Chen and Jiayu Sun and Shijie Liu and Zehuan Wang and Lei Yu and Chuan Liu and Fei Jiang and Wei Lin and Hao Wang and Jiawei Jiang and Xiao Yan},
      year={2026},
      eprint={2604.22881},
      archivePrefix={arXiv},
      primaryClass={cs.LG},
      url={https://arxiv.org/abs/2604.22881}, 
}

@misc{prefixcachePromptCache,
      title={Prompt Cache: Modular Attention Reuse for Low-Latency Inference}, 
      author={In Gim and Guojun Chen and Seung-seob Lee and Nikhil Sarda and Anurag Khandelwal and Lin Zhong},
      year={2024},
      eprint={2311.04934},
      archivePrefix={arXiv},
      primaryClass={cs.CL},
      url={https://arxiv.org/abs/2311.04934}, 
}

@inproceedings{prefixcachechunkattention,
    title = "{C}hunk{A}ttention: Efficient Self-Attention with Prefix-Aware {KV} Cache and Two-Phase Partition",
    author = "Ye, Lu  and
      Tao, Ze  and
      Huang, Yong  and
      Li, Yang",
    editor = "Ku, Lun-Wei  and
      Martins, Andre  and
      Srikumar, Vivek",
    booktitle = "Proceedings of the 62nd Annual Meeting of the Association for Computational Linguistics (Volume 1: Long Papers)",
    month = aug,
    year = "2024",
    address = "Bangkok, Thailand",
    publisher = "Association for Computational Linguistics",
    url = "https://aclanthology.org/2024.acl-long.623/",
    doi = "10.18653/v1/2024.acl-long.623",
    pages = "11608--11620"
}

@inproceedings{prefixcacheKVflow,
 author = {Pan, Zaifeng and PATEL, AJJKUMAR DAHYALAL and Shen, Yipeng and Hu, Zhengding and Guan, Yue and Li, Wan-Lu and Qin, Lianhui and Wang, Yida and Ding, Yufei},
 booktitle = {Advances in Neural Information Processing Systems},
 doi = {10.52202/085713-4208},
 editor = {D. Belgrave and C. Zhang and H. Lin and R. Pascanu and P. Koniusz and M. Ghassemi and N. Chen},
 pages = {126246--126265},
 publisher = {Curran Associates, Inc.},
 title = {KVFlow: Efficient Prefix Caching for Accelerating LLM-Based Multi-Agent Workflows},
 url = {https://proceedings.neurips.cc/paper_files/paper/2025/file/b7971d31a7d5eb0f1eed2f8f6f368195-Paper-Conference.pdf},
 volume = {38, Main Conference},
 year = {2025}
}

@inproceedings{CacheBlend,
author = {Yao, Jiayi and Li, Hanchen and Liu, Yuhan and Ray, Siddhant and Cheng, Yihua and Zhang, Qizheng and Du, Kuntai and Lu, Shan and Jiang, Junchen},
title = {CacheBlend: Fast Large Language Model Serving for RAG with Cached Knowledge Fusion},
year = {2025},
isbn = {9798400711961},
publisher = {Association for Computing Machinery},
address = {New York, NY, USA},
url = {https://doi.org/10.1145/3689031.3696098},
doi = {10.1145/3689031.3696098},
booktitle = {Proceedings of the Twentieth European Conference on Computer Systems},
pages = {94–109},
numpages = {16},
location = {Rotterdam, Netherlands},
series = {EuroSys '25}
}

@inproceedings {CacheSliede,
author = {Yang Liu and Yunfei Gu and Liqiang Zhang and Chentao Wu and Guangtao Xue and Jie Li and Minyi Guo and Junhao Hu and Jie Meng},
title = {{CacheSlide}: Unlocking Cross {Position-Aware} {KV} Cache Reuse for Accelerating {LLM} Serving},
booktitle = {24th USENIX Conference on File and Storage Technologies (FAST 26)},
year = {2026},
isbn = {978-1-939133-53-3},
address = {Santa Clara, CA},
pages = {83--99},
url = {https://www.usenix.org/conference/fast26/presentation/liu-yang},
publisher = {USENIX Association},
month = feb
}

@inproceedings{TPU,
author = {Jouppi, Norm and Kurian, George and Li, Sheng and Ma, Peter and Nagarajan, Rahul and Nai, Lifeng and Patil, Nishant and Subramanian, Suvinay and Swing, Andy and Towles, Brian and Young, Clifford and Zhou, Xiang and Zhou, Zongwei and Patterson, David A},
title = {TPU v4: An Optically Reconfigurable Supercomputer for Machine Learning with Hardware Support for Embeddings},
year = {2023},
isbn = {9798400700958},
publisher = {Association for Computing Machinery},
address = {New York, NY, USA},
url = {https://doi.org/10.1145/3579371.3589350},
doi = {10.1145/3579371.3589350},
booktitle = {Proceedings of the 50th Annual International Symposium on Computer Architecture},
articleno = {82},
numpages = {14},
location = {Orlando, FL, USA},
series = {ISCA '23}
}

@inproceedings{MetaMTIA,
author = {Coburn, Joel and Tang, Chunqiang and Asal, Sameer Abu and Agrawal, Neeraj and Chinta, Raviteja and Dixit, Harish and Dodds, Brian and Dwarakapuram, Saritha and Firoozshahian, Amin and Gao, Cao and Gondkar, Kaustubh and Graf, Tyler and Hu, Junhan and Huang, Jian and Hughes, Sterling and Hutchin, Adam and Jakka, Bhasker and Chen, Guoqiang Jerry and Kalyanaraman, Indu and Kamath, Ashwin and Kansal, Pankaj and Kazi, Erum and Levenstein, Roman and Maddury, Mahesh and Mastro, Alex and Medaiyese, Siji and Modi, Pritesh and Montgomery, Jack and Nadathur, Satish and Nagpal, Amit and Narasimha, Ashwin and Naumov, Maxim and Ozer, Eleanor and Park, Jongsoo and Ramani, Poorvaja and Reddy, Harikrishna and Reiss, David and Roy, Deboleena and Sekar, Sathish and Sharma, Arushi and Shetty, Pavan and Sukumaran-Rajam, Aravind and Tal, Eran and Tsai, Mike and Varshini, Shreya and Wareing, Richard and Wu, Olivia and Xie, Xiaolong and Yang, Jinghan and Yu, Hangchen and Zargar, Tanmay and Zeng, Zitong and Zhang, Feixiong and Matthews, Ajit and Jiao, Xun and Zhang, Jiyuan and Menage, Emmanuel and Stokke, Truls Edvard and Sourouri, Mohammed},
title = {Meta's Second Generation AI Chip: Model-Chip Co-Design and Productionization Experiences},
year = {2025},
isbn = {9798400712616},
publisher = {Association for Computing Machinery},
address = {New York, NY, USA},
url = {https://doi.org/10.1145/3695053.3731409},
doi = {10.1145/3695053.3731409},
booktitle = {Proceedings of the 52nd Annual International Symposium on Computer Architecture},
pages = {1689–1702},
numpages = {14},
location = {
},
series = {ISCA '25}
}

@INPROCEEDINGS{Ascend,
  author={Liao, Heng and Tu, Jiajin and Xia, Jing and Liu, Hu and Zhou, Xiping and Yuan, Honghui and Hu, Yuxing},
  booktitle={2021 IEEE International Symposium on High-Performance Computer Architecture (HPCA)}, 
  title={Ascend: a Scalable and Unified Architecture for Ubiquitous Deep Neural Network Computing : Industry Track Paper}, 
  year={2021},
  volume={},
  number={},
  pages={789-801},
  doi={10.1109/HPCA51647.2021.00071}}

@inproceedings{recommend4,
author = {Gupta, Udit and Hsia, Samuel and Saraph, Vikram and Wang, Xiaodong and Reagen, Brandon and Wei, Gu-Yeon and Lee, Hsien-Hsin S. and Brooks, David and Wu, Carole-Jean},
title = {DeepRecSys: a system for optimizing end-to-end at-scale neural recommendation inference},
year = {2020},
isbn = {9781728146614},
publisher = {IEEE Press},
url = {https://doi.org/10.1109/ISCA45697.2020.00084},
doi = {10.1109/ISCA45697.2020.00084},
booktitle = {Proceedings of the ACM/IEEE 47th Annual International Symposium on Computer Architecture},
pages = {982–995},
numpages = {14},
location = {Virtual Event},
series = {ISCA '20}
}

@misc{recommend5,
      title={COLD: Towards the Next Generation of Pre-Ranking System}, 
      author={Zhe Wang and Liqin Zhao and Biye Jiang and Guorui Zhou and Xiaoqiang Zhu and Kun Gai},
      year={2020},
      eprint={2007.16122},
      archivePrefix={arXiv},
      primaryClass={cs.IR},
      url={https://arxiv.org/abs/2007.16122}, 
}

@article{PQANNS,
author = {Jegou, Herve and Douze, Matthijs and Schmid, Cordelia},
title = {Product Quantization for Nearest Neighbor Search},
year = {2011},
issue_date = {January 2011},
publisher = {IEEE Computer Society},
address = {USA},
volume = {33},
number = {1},
issn = {0162-8828},
url = {https://doi.org/10.1109/TPAMI.2010.57},
doi = {10.1109/TPAMI.2010.57},
journal = {IEEE Trans. Pattern Anal. Mach. Intell.},
month = jan,
pages = {117–128},
numpages = {12}
}

@inproceedings{HASHANNS,
author = {Shrivastava, Anshumali and Li, Ping},
title = {Asymmetric LSH (ALSH) for sublinear time Maximum Inner Product Search (MIPS)},
year = {2014},
publisher = {MIT Press},
address = {Cambridge, MA, USA},
booktitle = {Proceedings of the 28th International Conference on Neural Information Processing Systems - Volume 2},
pages = {2321–2329},
numpages = {9},
location = {Montreal, Canada},
series = {NIPS'14}
}

@inproceedings{collaborativeFilter,
author = {He, Xiangnan and Liao, Lizi and Zhang, Hanwang and Nie, Liqiang and Hu, Xia and Chua, Tat-Seng},
title = {Neural Collaborative Filtering},
year = {2017},
isbn = {9781450349130},
publisher = {International World Wide Web Conferences Steering Committee},
address = {Republic and Canton of Geneva, CHE},
url = {https://doi.org/10.1145/3038912.3052569},
doi = {10.1145/3038912.3052569},
booktitle = {Proceedings of the 26th International Conference on World Wide Web},
pages = {173–182},
numpages = {10},
location = {Perth, Australia},
series = {WWW '17}
}

@misc{DLRM1,
      title={Wide \& Deep Learning for Recommender Systems}, 
      author={Heng-Tze Cheng and Levent Koc and Jeremiah Harmsen and Tal Shaked and Tushar Chandra and Hrishi Aradhye and Glen Anderson and Greg Corrado and Wei Chai and Mustafa Ispir and Rohan Anil and Zakaria Haque and Lichan Hong and Vihan Jain and Xiaobing Liu and Hemal Shah},
      year={2016},
      eprint={1606.07792},
      archivePrefix={arXiv},
      primaryClass={cs.LG},
      url={https://arxiv.org/abs/1606.07792}, 
}

@inproceedings{DLRM3,
author = {Tang, Hongyan and Liu, Junning and Zhao, Ming and Gong, Xudong},
title = {Progressive Layered Extraction (PLE): A Novel Multi-Task Learning (MTL) Model for Personalized Recommendations},
year = {2020},
isbn = {9781450375832},
publisher = {Association for Computing Machinery},
address = {New York, NY, USA},
url = {https://doi.org/10.1145/3383313.3412236},
doi = {10.1145/3383313.3412236},
booktitle = {Proceedings of the 14th ACM Conference on Recommender Systems},
pages = {269–278},
numpages = {10},
location = {Virtual Event, Brazil},
series = {RecSys '20}
}

@inproceedings{DLRM4,
author = {Wang, Ruoxi and Shivanna, Rakesh and Cheng, Derek and Jain, Sagar and Lin, Dong and Hong, Lichan and Chi, Ed},
title = {DCN V2: Improved Deep \& Cross Network and Practical Lessons for Web-scale Learning to Rank Systems},
year = {2021},
isbn = {9781450383127},
publisher = {Association for Computing Machinery},
address = {New York, NY, USA},
url = {https://doi.org/10.1145/3442381.3450078},
doi = {10.1145/3442381.3450078},
booktitle = {Proceedings of the Web Conference 2021},
pages = {1785–1797},
numpages = {13},
location = {Ljubljana, Slovenia},
series = {WWW '21}
}

@inproceedings{DLRM5,
author = {Xia, Xue and Eksombatchai, Pong and Pancha, Nikil and Badani, Dhruvil Deven and Wang, Po-Wei and Gu, Neng and Joshi, Saurabh Vishwas and Farahpour, Nazanin and Zhang, Zhiyuan and Zhai, Andrew},
title = {TransAct: Transformer-based Realtime User Action Model for Recommendation at Pinterest},
year = {2023},
isbn = {9798400701030},
publisher = {Association for Computing Machinery},
address = {New York, NY, USA},
url = {https://doi.org/10.1145/3580305.3599918},
doi = {10.1145/3580305.3599918},
booktitle = {Proceedings of the 29th ACM SIGKDD Conference on Knowledge Discovery and Data Mining},
pages = {5249–5259},
numpages = {11},
location = {Long Beach, CA, USA},
series = {KDD '23}
}

@inproceedings{DLRM6,
author = {Zhou, Guorui and Zhu, Xiaoqiang and Song, Chenru and Fan, Ying and Zhu, Han and Ma, Xiao and Yan, Yanghui and Jin, Junqi and Li, Han and Gai, Kun},
title = {Deep Interest Network for Click-Through Rate Prediction},
year = {2018},
isbn = {9781450355520},
publisher = {Association for Computing Machinery},
address = {New York, NY, USA},
url = {https://doi.org/10.1145/3219819.3219823},
doi = {10.1145/3219819.3219823},
booktitle = {Proceedings of the 24th ACM SIGKDD International Conference on Knowledge Discovery \& Data Mining},
pages = {1059–1068},
numpages = {10},
location = {London, United Kingdom},
series = {KDD '18}
}

@inproceedings{kuairand,
author = {Gao, Chongming and Li, Shijun and Zhang, Yuan and Chen, Jiawei and Li, Biao and Lei, Wenqiang and Jiang, Peng and He, Xiangnan},
title = {KuaiRand: An Unbiased Sequential Recommendation Dataset with Randomly Exposed Videos},
year = {2022},
isbn = {9781450392365},
publisher = {Association for Computing Machinery},
address = {New York, NY, USA},
url = {https://doi.org/10.1145/3511808.3557624},
doi = {10.1145/3511808.3557624},
booktitle = {Proceedings of the 31st ACM International Conference on Information \& Knowledge Management},
pages = {3953–3957},
numpages = {5},
location = {Atlanta, GA, USA},
series = {CIKM '22}
}

@article{movielens,
author = {Harper, F. Maxwell and Konstan, Joseph A.},
title = {The MovieLens Datasets: History and Context},
year = {2015},
issue_date = {January 2016},
publisher = {Association for Computing Machinery},
address = {New York, NY, USA},
volume = {5},
number = {4},
issn = {2160-6455},
url = {https://doi.org/10.1145/2827872},
doi = {10.1145/2827872},
journal = {ACM Trans. Interact. Intell. Syst.},
month = dec,
articleno = {19},
numpages = {19}
}

@article{onnxim,
author = {Ham, Hyungkyu and Yang, Wonhyuk and Shin, Yunseon and Woo, Okkyun and Heo, Guseul and Lee, Sangyeop and Park, Jongse and Kim, Gwangsun},
title = {ONNXim: A Fast, Cycle-Level Multi-Core NPU Simulator},
year = {2024},
issue_date = {July-Dec. 2024},
publisher = {IEEE Computer Society},
address = {USA},
volume = {23},
number = {2},
issn = {1556-6056},
url = {https://doi.org/10.1109/LCA.2024.3484648},
doi = {10.1109/LCA.2024.3484648},
journal = {IEEE Comput. Archit. Lett.},
month = jul,
pages = {219–222},
numpages = {4}
}

@article{ramulator2,
author = {Luo, Haocong and Tu{\u g}rul, Yahya Can and Bostanc{\i}, F. Nisa and Olgun, Ataberk and Ya{\u g}l{\i}k{\c c}{\i}, A. Giray and Mutlu, Onur},
title = {Ramulator 2.0: A Modern, Modular, and Extensible DRAM Simulator},
year = {2024},
issue_date = {Jan.-June 2024},
publisher = {IEEE Computer Society},
address = {USA},
volume = {23},
number = {1},
issn = {1556-6056},
url = {https://doi.org/10.1109/LCA.2023.3333759},
doi = {10.1109/LCA.2023.3333759},
journal = {IEEE Comput. Archit. Lett.},
month = jan,
pages = {112–116},
numpages = {5}
}

@inproceedings {femu,
author = {Huaicheng Li and Mingzhe Hao and Michael Hao Tong and Swaminathan Sundararaman and Matias Bj{\o}rling and Haryadi S. Gunawi},
title = {The {CASE} of {FEMU}: Cheap, Accurate, Scalable and Extensible Flash Emulator},
booktitle = {16th USENIX Conference on File and Storage Technologies (FAST 18)},
year = {2018},
isbn = {978-1-931971-42-3},
address = {Oakland, CA},
pages = {83--90},
url = {https://www.usenix.org/conference/fast18/presentation/li},
publisher = {USENIX Association},
month = feb
}

@Manual{recsysExample,
  title = {RecSys Examples: A collection of recommender system implementations},
  author = {NVIDIA Corporation},
  year = {2024},
  url = {https://github.com/NVIDIA/recsys-examples},
}

@inproceedings{recssd,
author = {Wilkening, Mark and Gupta, Udit and Hsia, Samuel and Trippel, Caroline and Wu, Carole-Jean and Brooks, David and Wei, Gu-Yeon},
title = {RecSSD: near data processing for solid state drive based recommendation inference},
year = {2021},
isbn = {9781450383172},
publisher = {Association for Computing Machinery},
address = {New York, NY, USA},
url = {https://doi.org/10.1145/3445814.3446763},
doi = {10.1145/3445814.3446763},
booktitle = {Proceedings of the 26th ACM International Conference on Architectural Support for Programming Languages and Operating Systems},
pages = {717–729},
numpages = {13},
location = {Virtual, USA},
series = {ASPLOS '21}
}

@INPROCEEDINGS {rmssd,
author = { Sun, Xuan and Wan, Hu and Li, Qiao and Yang, Chia-Lin and Kuo, Tei-Wei and Xue, Chun Jason },
booktitle = { 2022 IEEE International Symposium on High-Performance Computer Architecture (HPCA) },
title = {{ RM-SSD: In-Storage Computing for Large-Scale Recommendation Inference }},
year = {2022},
volume = {},
ISSN = {},
pages = {1056-1070},
doi = {10.1109/HPCA53966.2022.00081},
url = {https://doi.ieeecomputersociety.org/10.1109/HPCA53966.2022.00081},
publisher = {IEEE Computer Society},
address = {Los Alamitos, CA, USA},
month =apr}










\end{document}